\documentclass{article}

\usepackage{PRIMEarxiv}

\usepackage{etoolbox}
\makeatletter
\patchcmd{\@maketitle}{\Large\sc}{\LARGE\sc}{}{}
\makeatother

\usepackage[utf8]{inputenc}
\usepackage[T1]{fontenc}
\usepackage{microtype}

\usepackage{amsmath}
\usepackage{amssymb}
\usepackage{amsfonts}
\usepackage{amsthm}

\newtheorem{proposition}{Proposition}

\usepackage{enumitem}
\usepackage{booktabs}
\usepackage[dvipsnames]{xcolor}
\usepackage{graphicx}
\usepackage{placeins}
\graphicspath{{media/}}
\usepackage{fancyhdr}
\usepackage{url}
\usepackage{natbib}
\setcitestyle{authoryear,round,aysep={, },yysep={, },semicolon}

\usepackage[hidelinks]{hyperref}

\makeatletter
\renewcommand\@biblabel[1]{}
\makeatother

\newcommand{\SM}[1]{Section~#1 of the Supplementary Materials}

\newcommand{\ind}{\mathbf{1}}
\newcommand{\Sbar}{\bar S}
\newcommand{\fbar}{\bar f}
\newcommand{\mtresult}[1]{\medskip\noindent\textbf{#1}\quad}

\title{A Temporally Coherent Model-Agnostic Decomposition of the Difference in Survival}

\author{
  Hyunwook Koh \\
  Department of Applied Mathematics and Statistics \\
  The State University of New York, Korea \\
  119 Songdo Moonhwa-ro, Yeonsu-gu, Incheon 21985, South Korea\\
  Email: \texttt{hyunwook.koh@stonybrook.edu}}

\begin{document}

\maketitle

\begin{abstract}
A difference in survival between two groups can reflect differences in covariate distributions and in how the covariates relate to survival. We propose a model-agnostic decomposition of this difference into a structure effect, due to the conditional survival functions, and a composition effect, due to the covariate distributions and divided into covariate-specific composition effects. The decomposition is the Owen value of a time-indexed cooperative game that switches the conditional survival function and the covariates of the reference group to those of the comparison group. The covariate-specific composition effects can depend on how the covariate distributions are coupled, that is, how members of the two groups are paired. We use the minimum-switching-distortion coupling, which keeps the partly switched (hybrid) covariate vectors as close as possible to the observed ones. Depending only on the covariates, this coupling serves all time points, making the decomposition temporally coherent: the effects on the survival probability are curves over follow-up, whose integrals give the effects on the restricted mean survival time. The decomposition can be estimated with any predictive model for the conditional survival function, including machine-learning models, and its plug-in estimators are consistent when these models are uniformly consistent. Simulations show no spurious attributions, consistency, and accuracy with flexible models. We apply the decomposition to differences in survival by sex in a cohort study and by race among hospitalized adults.
\end{abstract}

\keywords{Blinder--Oaxaca decomposition \and Explainable machine learning \and Game-theoretic attribution \and Optimal transport \and Survival analysis}

\section{Introduction}
\label{sec:introduction}

Survival outcomes, times to an event that are often subject to right censoring, can differ between groups defined by demographic factors, treatment, or exposure status. A natural question is how much of such a difference reflects differences in the distributions of the covariates, such as clinical, socioeconomic, behavioral, genetic, or microbial characteristics of the subjects, and how much reflects differences in how the covariates relate to survival. Answering it requires decomposing the difference in a survival target, such as the survival probability at a given time or the restricted mean survival time (RMST), into a structure effect, due to the conditional survival functions, and a composition effect, due to the covariate distributions. It also requires attributing the composition effect to individual covariates. Covariate effects, such as hazard ratios, do not provide this attribution, because a covariate that strongly affects survival can account for little of the difference if it is similarly distributed in the two groups.\\
\indent In linear regression, the classical approach is the Blinder--Oaxaca decomposition (Blinder, 1973; Oaxaca, 1973), whose structure effect reflects differences in the intercepts and coefficients and whose composition effect is a coefficient-weighted sum of differences in covariate means and hence additive across the covariates. It has been extended to binary outcomes (Fairlie, 2005), reweighting estimators (DiNardo et al., 1996), and entire distributions (Chernozhukov et al., 2013); see Fortin et al. (2011) for a review. For nonlinear models, however, the attribution of the composition effect to individual covariates depends on the order in which the covariates are switched, a problem that the Shapley value (Shapley, 1953) resolves by averaging over all orders (Shorrocks, 2013).\\
\indent For survival outcomes, decompositions into structure and composition effects remain comparatively underdeveloped (Delgado and Garc\'ia-Suaza, 2025). Powers and Yun (2009) decomposed differences in hazard rates under a piecewise constant exponential model. On the hazard scale, however, the marginal hazard averages the conditional hazard over the covariate distribution of the survivors, which changes over time, and hazard ratios are noncollapsible (Hern\'an, 2010; Martinussen and Vansteelandt, 2013). Both complicate the separation of the two effects. On the survival scale, Eberly et al. (2013) extended the Peters--Belson approach to survival outcomes by comparing the observed survival of one group with that predicted by a Cox model fitted to the other. Delgado and Garc\'ia-Suaza (2025) reweighted the conditional distribution of a survival outcome, estimated by a Cox model or nonparametrically, to the covariate distribution of the other group. Both focus on the aggregate composition effect. Linear regression on pseudo-observations (Andersen et al., 2003, 2004) or with inverse probability of censoring weighting (IPCW) (Tian et al., 2014) extends the classical decomposition to survival probabilities and the RMST, but a linear model for a bounded target is easily misspecified. Existing decompositions of differences in survival thus rely on specific models or do not attribute the composition effect to individual covariates in an order-invariant way.\\
\indent Machine-learning models for survival outcomes, such as random survival forests (Ishwaran et al., 2008), gradient boosting (Ridgeway, 1999), and deep neural networks (Katzman et al., 2018), can capture nonlinear effects and interactions that are difficult to specify in traditional models. Shapley-value explanations (Lundberg and Lee, 2017) have been adapted to such models: SurvSHAP attributes the predicted survival function of a subject to the covariates over time (Krzyzi\'nski et al., 2023). Such explanations describe the predictions of one model for one subject, not the difference in survival between two groups. For fully observed outcomes, the difference in mean outcome can be decomposed in a model-agnostic way (Koh, 2026). There, the Owen value (Owen, 1977) of a cooperative switching game allocates the difference first between the conditional mean functions and the covariate distributions and then among the covariates. Switching only some of the covariates requires a coupling of the two covariate distributions, that is, a pairing of the members of the two groups: each member of one group takes the switched covariates from its partner in the other, forming a hybrid covariate vector. The minimum-switching-distortion (MSD) coupling keeps these hybrid covariate vectors as close as possible to the observed ones. Survival outcomes raise two issues: the outcome is censored, and the survival function is indexed by time, so that decompositions at different time points and for different targets should agree with each other.\\
\indent In this paper, we develop a game-theoretic decomposition of the difference in survival that addresses these issues. First, temporal coherence: it decomposes the entire survival curve with a single coupling. Each survival target, such as the survival probability at a given time or the RMST, is decomposed by the Owen value of a time-indexed cooperative switching game. Because the coupling depends only on the baseline covariates, one coupling serves all time points, and the effects on any target are integrals of the effect curves on the survival probability. The covariate-specific composition effects thus show when during follow-up each covariate contributes to the difference. Second, optimal coupling: even under correctly specified Cox models, the covariate-specific composition effects can depend on the coupling, so that any attribution of the composition effect to individual covariates rests on a coupling, chosen explicitly or implicitly. We use the MSD coupling of Koh (2026), an optimal transport coupling that keeps the hybrid covariate vectors as close as possible to the observed ones simultaneously for all subsets of switched covariates. This limits extrapolation of the predictive models. Third, model-agnostic estimation: the conditional survival function is identified under conditionally independent censoring and can be estimated by any predictive model, and, under regularity conditions, the plug-in estimators of all effects are consistent uniformly over time when the predictive models are uniformly consistent.\\
\indent In simulation studies, we evaluate the estimators with a Cox model, gradient boosting, and a random survival forest, under proportional hazards and under accelerated failure time models with nonlinear effects. We find (i) no spurious attributions: covariates with the same distribution in both groups or without an effect on survival receive composition effects close to zero; (ii) consistency: the errors decrease as the sample size increases; and (iii) accuracy with flexible models: the estimated effect curves are close to the true curves. We then apply the decomposition to two data sets with time to death as the outcome. In a population-based cohort of adults aged 50 years or older (Dispenzieri et al., 2012), we decompose the difference in survival over 12 years between men and women, with age and serum free light chain concentrations as covariates. In a study of seriously ill hospitalized adults (Knaus et al., 1995), we decompose the difference in survival over 2 years between Black and White patients, with age, sex, diagnosis, cancer, comorbidities, and illness severity scores as covariates.\\
\indent Section~\ref{sec:methods} presents the methods, Section~\ref{sec:simulation} evaluates them in simulation studies, Section~\ref{sec:application} applies them to two data sets, and Section~\ref{sec:discussion} concludes with a discussion.

\section{Methods}
\label{sec:methods}

The decomposition is the Owen value (Owen, 1977) of a time-indexed cooperative switching game that builds on Koh (2026). We define the survival targets (Section~\ref{sec:targets}), construct the temporally coherent decomposition with the MSD coupling and summarize its properties (Section~\ref{sec:decomposition}), and describe its model-agnostic estimation from censored observations and establish the consistency of the estimators (Section~\ref{sec:estimation}).

\subsection{Survival Targets and Identification}
\label{sec:targets}

For each group $g\in\{A,B\}$, we let $T_g>0$ denote an event time, $C_g>0$ a censoring time, and $X_g=(X_{g1},\dots,X_{gp})^\top\in\mathbb{R}^p$ a vector of baseline covariates with distribution $P_g$, which has finite second moments and covariance matrix $\Sigma_{X_g}$. We observe $\tilde T_g:=\min(T_g,C_g)$, $\delta_g:=\ind(T_g\le C_g)$, and $X_g$. We let $S_g(t\mid x):=\Pr(T_g>t\mid X_g=x)$ and $G_g(t\mid x):=\Pr(C_g>t\mid X_g=x)$ denote the conditional survival functions of the event and censoring times, and $\Theta_g(t\mid x)$ the conditional cumulative hazard function of $T_g$, with $\Theta_g(\mathrm{d}t\mid x):=\Pr(T_g\in\mathrm{d}t\mid X_g=x)/S_g(t-\mid x)$, so that $S_g(t\mid x)=\prod_{u\in(0,t]}\{1-\Theta_g(\mathrm{d}u\mid x)\}$ is a product integral (Andersen et al., 1993). Writing $\mathbb{E}_{P_g}$ for expectation over $X\sim P_g$, the marginal survival function is
\begin{equation*}
S_g(t):=\Pr(T_g>t)=\mathbb{E}_{P_g}\{S_g(t\mid X)\},
\qquad t\ge0.
\end{equation*}
\noindent \textbf{Survival targets.} We fix a time horizon $\tau>0$, chosen so that both groups retain adequate numbers of subjects at risk. A survival target is specified by a nonzero finite Borel measure $\nu$ on $[0,\tau]$, with $t_\nu:=\max\operatorname{supp}(\nu)$, through the bounded outcome $Y_{g,\nu}:=b_\nu(T_g)$ with $b_\nu(s):=\nu([0,s))$. By Tonelli's theorem, its conditional mean, which we call the target function, and its marginal mean are
\begin{equation}\label{eq:target-functions}
f_{g,\nu}(x):=\mathbb{E}(Y_{g,\nu}\mid X_g=x)=\int_{[0,\tau]}S_g(t\mid x)\,\nu(\mathrm{d}t),
\qquad
\mu_{g,\nu}:=\mathbb{E}(Y_{g,\nu})=\mathbb{E}_{P_g}\{f_{g,\nu}(X)\},
\end{equation}
and the difference between the groups is $\Delta_\nu:=\mu_{A,\nu}-\mu_{B,\nu}$. For the point mass $\nu_t$ at $t$, $f_{g,\nu_t}(x)=S_g(t\mid x)$, and $\Delta(t):=\Delta_{\nu_t}=S_A(t)-S_B(t)$ is the difference in survival probability at $t$. For the Lebesgue measure on $[0,\tau]$, $f_{g,\nu}(x)=\int_0^\tau S_g(t\mid x)\,\mathrm{d}t$ is the conditional RMST, and $\Delta_\nu$ is the difference in the RMST up to $\tau$ (Royston and Parmar, 2013). Every such target is an average over $P_g$ of a function of the covariates, which is the structure that the decomposition exploits; hazard-based quantities lack this structure.\\
\noindent \textbf{Identification.} We assume that, for each $g\in\{A,B\}$,
\begin{enumerate}[label=(A\arabic*)]
\item \emph{Conditionally independent censoring.} $T_g$ and $C_g$ are independent given $X_g$.
\item \emph{Censoring positivity.} There exists $\eta_0>0$ such that $G_g(\tau\mid x)\ge\eta_0$ for $P_g$-almost every $x$.
\end{enumerate}
Under (A1) and (A2), $\Theta_g(\mathrm{d}t\mid x)$ is identified from the observed data for $P_g$-almost every $x$ and every $t\in(0,\tau]$ with $S_g(t-\mid x)>0$, and hence $S_g(t\mid x)$, $f_{g,\nu}$, and $\mu_{g,\nu}$ are identified on $[0,\tau]$ (\SM{S1}).

\subsection{Game-Theoretic Decomposition over Time}
\label{sec:decomposition}

\subsubsection{Time-Indexed Switching Game and Owen Value}
\label{sec:game}

We take group $B$ as the reference group and group $A$ as the comparison group. The player set $N:=\{M,C_1,\dots,C_p\}$ consists of a model switch $M$, which replaces $S_B(\cdot\mid\cdot)$ by $S_A(\cdot\mid\cdot)$, and covariate switches $C_j$, which replace $X_{Bj}$ by $X_{Aj}$; it is partitioned into the \textit{a priori} unions $U_M:=\{M\}$ and $U_C:=\{C_1,\dots,C_p\}$, with $\mathcal{P}:=\{U_M,U_C\}$. Given a coupling $\pi$ of $P_A$ and $P_B$, that is, a joint distribution of $(X_A,X_B)$ with marginals $P_A$ and $P_B$, the hybrid covariate vector $X_{\Omega(H)}$, for $H\subseteq[p]:=\{1,\dots,p\}$, takes its $j$th coordinate from $X_A$ if $j\in H$ and from $X_B$ otherwise. For a coalition $\mathcal{S}\subseteq N$, let $H(\mathcal{S}):=\{j\in[p]:C_j\in\mathcal{S}\}$, and let $g(\mathcal{S}):=A$ if $M\in\mathcal{S}$ and $g(\mathcal{S}):=B$ otherwise. The time-indexed characteristic function is
\begin{equation}\label{eq:game-t}
v_t^\pi(\mathcal{S})
:=
\mathbb{E}_\pi\bigl\{S_{g(\mathcal{S})}\bigl(t\mid X_{\Omega(H(\mathcal{S}))}\bigr)\bigr\}-S_B(t),
\qquad t\in[0,\tau].
\end{equation}
Thus $v_t^\pi(\mathcal{S})$ is the change in the survival probability at $t$ when the switches in $\mathcal{S}$ are applied to group $B$, with $v_t^\pi(\emptyset)=0$ and $v_t^\pi(N)=\Delta(t)$.\\
\indent We allocate $\Delta(t)$ by the Owen value of $(N,v_t^\pi)$ under $\mathcal{P}$, which first divides $\Delta(t)$ between the two unions and then divides the share of $U_C$ among the covariates. With $d_t:=S_A(t\mid\cdot)-S_B(t\mid\cdot)$ and $\Sbar_t:=\{S_A(t\mid\cdot)+S_B(t\mid\cdot)\}/2$, the payoffs of $M$ and $U_C$ are (Koh, 2026; \SM{S2})
\begin{equation}\label{eq:aggregate-t}
\Lambda(t)=\tfrac12\mathbb{E}_{P_A}\{d_t(X)\}+\tfrac12\mathbb{E}_{P_B}\{d_t(X)\},
\qquad
\Gamma(t)=\mathbb{E}_{P_A}\{\Sbar_t(X)\}-\mathbb{E}_{P_B}\{\Sbar_t(X)\},
\end{equation}
and the payoff of $C_j$ is
\begin{equation}\label{eq:gamma-j-t}
\Gamma_j^\pi(t)
=
\sum_{H\subseteq[p]\setminus\{j\}}
\kappa_{|H|}
\Bigl[
\mathbb{E}_\pi\bigl\{\Sbar_t(X_{\Omega(H\cup\{j\})})\bigr\}
-\mathbb{E}_\pi\bigl\{\Sbar_t(X_{\Omega(H)})\bigr\}
\Bigr],
\qquad
\kappa_k:=\frac{k!\,(p-k-1)!}{p!},
\end{equation}
with $\Delta(t)=\Lambda(t)+\Gamma(t)$ and $\sum_{j=1}^p\Gamma_j^\pi(t)=\Gamma(t)$. The structure effect $\Lambda(t)$ is the change in survival probability from $S_B(t\mid\cdot)$ to $S_A(t\mid\cdot)$, averaged over the two covariate distributions, and reflects differences between the conditional survival functions. The composition effect $\Gamma(t)$ is the change from $P_B$ to $P_A$, averaged over the two conditional survival functions, and the covariate-specific composition effect $\Gamma_j^\pi(t)$ is the part of $\Gamma(t)$ attributed to covariate $j$. We refer to $\Lambda(t)$ and $\Gamma(t)$ as the aggregate effects.\\
\indent With the cross-evaluated survival probabilities $\mu_{r\mid s}(t):=\mathbb{E}_{P_s}\{S_r(t\mid X)\}$, $r,s\in\{A,B\}$, they are $\Lambda(t)=\tfrac12\{\mu_{A\mid A}(t)+\mu_{A\mid B}(t)-\mu_{B\mid A}(t)-\mu_{B\mid B}(t)\}$ and $\Gamma(t)=\tfrac12\{\mu_{A\mid A}(t)+\mu_{B\mid A}(t)-\mu_{A\mid B}(t)-\mu_{B\mid B}(t)\}$, which are identified when $P_A$ and $P_B$ are mutually absolutely continuous. Since the hybrid covariate vectors need not lie in the support of $P_A$ or $P_B$, we take $S_g(t\mid x)$ to be defined for every $x\in\mathbb{R}^p$, as a survival function in $t$ that is measurable in $x$; outside the support of $P_g$, it is the extension implied by the predictive model, on which $\Gamma_j^\pi(t)$ may then depend.\\
\indent For a target $\nu$, replacing $S_g(t\mid\cdot)$ and $S_B(t)$ in Eq.~\eqref{eq:game-t} by $f_{g,\nu}$ and $\mu_{B,\nu}$ defines a game $(N,v_\nu^\pi)$, whose payoffs $\Lambda_\nu$, $\Gamma_\nu$, and $\Gamma_{j,\nu}^\pi$ are given by Eqs.~\eqref{eq:aggregate-t} and~\eqref{eq:gamma-j-t} with $d_t$ and $\Sbar_t$ replaced by $d_\nu:=f_{A,\nu}-f_{B,\nu}$ and $\fbar_\nu:=(f_{A,\nu}+f_{B,\nu})/2$.

\subsubsection{Temporal Coherence and the Coupling}
\label{sec:coherence}

\begin{proposition}[Temporal coherence]
\label{prop:coherence}
For any coupling $\pi$ and any nonzero finite Borel measure $\nu$ on $[0,\tau]$, $v_\nu^\pi(\mathcal{S})=\int_{[0,\tau]}v_t^\pi(\mathcal{S})\,\nu(\mathrm{d}t)$ for every $\mathcal{S}\subseteq N$, and hence
\begin{equation*}
\Lambda_\nu=\int_{[0,\tau]}\Lambda(t)\,\nu(\mathrm{d}t),
\qquad
\Gamma_\nu=\int_{[0,\tau]}\Gamma(t)\,\nu(\mathrm{d}t),
\qquad
\Gamma_{j,\nu}^\pi=\int_{[0,\tau]}\Gamma_j^\pi(t)\,\nu(\mathrm{d}t),
\qquad j\in[p].
\end{equation*}
The proof is given in \SM{S2}.
\end{proposition}

\indent In particular, the effects on the RMST are the integrals over $[0,\tau]$ of the effects on the survival probability, so that the curves $t\mapsto\Lambda(t)$, $\Gamma(t)$, and $\Gamma_j^\pi(t)$ determine the decomposition of every target. This requires one coupling for all time points; couplings chosen separately for each $t$ or $\nu$ need not have this property.\\
\indent Whereas the aggregate effects do not involve the coupling, $\Gamma_j^\pi(t)$ depends on $\pi$ through the hybrid covariate vectors. We use the MSD coupling (Koh, 2026),
\begin{equation}\label{eq:msd}
\pi^\star
\in
\operatorname*{arg\,min}_{\pi}
\mathbb{E}_\pi\Biggl\{\sum_{j\in J}\left(\frac{X_{Aj}-X_{Bj}}{s_j}\right)^2\Biggr\},
\qquad
s_j^2:=\tfrac12\bigl\{(\Sigma_{X_A})_{jj}+(\Sigma_{X_B})_{jj}\bigr\},
\qquad
J:=\{j\in[p]:s_j>0\},
\end{equation}
where the minimum is over all couplings of $P_A$ and $P_B$, and multiple minimizers are resolved by a prespecified deterministic tie-breaking rule (Koh, 2026). For every $H$, the standardized squared distances of $X_{\Omega(H)}$ from $X_A$ and from $X_B$ sum to that between $X_A$ and $X_B$, so that the MSD coupling minimizes, simultaneously for all $H$, the expected sum of these distances. Keeping the hybrid covariate vectors close to the observed ones limits the dependence of the covariate-specific composition effects on the extension of $S_g(t\mid\cdot)$ outside the support of $P_g$. Because $\pi^\star$ depends only on the baseline covariates, which are not subject to censoring, it serves all time points and targets, as Proposition~\ref{prop:coherence} requires. We write $\Gamma_j(t):=\Gamma_j^{\pi^\star}(t)$ and $\Gamma_{j,\nu}:=\Gamma_{j,\nu}^{\pi^\star}$, so that $\Delta(t)=\Lambda(t)+\sum_{j=1}^p\Gamma_j(t)$ for every $t$ and $\Delta_\nu=\Lambda_\nu+\sum_{j=1}^p\Gamma_{j,\nu}$ for every $\nu$.

\subsubsection{Properties}
\label{sec:properties}

Let $\mathcal{X}:=\prod_{j=1}^p(\mathcal{X}_{Aj}\cup\mathcal{X}_{Bj})$, where $\mathcal{X}_{gj}$ denotes the support of $X_{gj}$, so that $\mathcal{X}$ contains the support of every hybrid covariate vector for every coupling. Since the target functions $f_{A,\nu}$ and $f_{B,\nu}$ play the role of conditional mean functions, the following properties hold for any nonzero finite Borel measure $\nu$ on $[0,\tau]$, including $\nu_t$ for $t\in[0,\tau]$ (Koh, 2026; \SM{S2}).
\begin{enumerate}[label=(\roman*)]
\item \emph{Efficiency.} $\Delta_\nu=\Lambda_\nu+\Gamma_\nu$ and $\sum_{j=1}^p\Gamma_{j,\nu}^\pi=\Gamma_\nu$ for every coupling $\pi$.
\item \emph{Coupling invariance.} $\Lambda_\nu$ and $\Gamma_\nu$ do not depend on $\pi$. If $\fbar_\nu(x)=a_0+\sum_{l=1}^p\psi_l(x_l)$ for $x\in\mathcal{X}$, then $\Gamma_{j,\nu}^\pi=\mathbb{E}_{P_A}\{\psi_j(X_j)\}-\mathbb{E}_{P_B}\{\psi_j(X_j)\}$ for every $\pi$ and $j\in[p]$.
\item \emph{Null effects.} If $S_A(t\mid x)=S_B(t\mid x)$ for every $t\in[0,t_\nu]$ and $P_A$- and $P_B$-almost every $x$, then $\Lambda_\nu=0$. If $P_A=P_B$, then $\Gamma_{j,\nu}=0$ for every $j\in[p]$.
\item \emph{Antisymmetry.} Exchanging the groups reverses the signs of $\Lambda_\nu$ and $\Gamma_\nu$, and also of each $\Gamma_{j,\nu}$ if the MSD coupling is unique or its tie-breaking rule is equivariant to exchanging the groups.
\end{enumerate}

\indent By property~(ii), target functions that are additive in the covariates yield coupling-invariant covariate-specific composition effects. For survival probabilities, this fails even under correctly specified Cox proportional hazards models (Cox, 1972), so that the coupling must be specified explicitly.

\begin{proposition}[Coupling dependence under the Cox model]
\label{prop:cox}
Suppose that $S_g(t\mid x)=\exp\{-\Theta_{0g}(t)\exp(x^\top\beta_g)\}$ for $g\in\{A,B\}$, with baseline cumulative hazard functions $\Theta_{0g}$, and fix $t$ with $\Theta_{0A}(t)>0$. If $\beta_{Aj}\beta_{Ak}\neq0$ for some $j\neq k$ and $\beta_A$ is not a scalar multiple of $\beta_B$, then $\Sbar_t$ is not additive on any open subset of $\mathbb{R}^p$. Hence, if $\mathcal{X}$ has a nonempty interior, the condition for coupling invariance in property~(ii) fails. The proof is given in \SM{S3}.
\end{proposition}

\subsection{Estimation}
\label{sec:estimation}

For each group $g\in\{A,B\}$, $\{(\tilde T_{gi},\delta_{gi},X_{gi}):i=1,\dots,n_g\}$ is a random sample, independent of that of the other group. The decomposition requires estimates of $f_{A,\nu}$ and $f_{B,\nu}$ that can be evaluated at observed and hybrid covariate vectors, and we fit them separately for the two groups.\\
\noindent \textbf{Predictive models.} We estimate the conditional survival function, requiring $t\mapsto\hat S_g(t\mid x)$ to be a survival function for every $x$, and set $\hat f_{g,\nu}(x):=\int_{[0,\tau]}\hat S_g(t\mid x)\,\nu(\mathrm{d}t)$. Suitable models include Cox models with the Breslow estimator (Cox, 1972; Breslow, 1972), random survival forests (Ishwaran et al., 2008), gradient boosting and neural networks with the negative log partial likelihood (Ridgeway, 1999; Katzman et al., 2018), and parametric and discrete-time hazard models (\SM{S4}). Models are compared by the cross-validated IPCW risk, whose population version equals, under (A1) and (A2), the squared-error risk $\mathbb{E}[\{Y_{g,\nu}-f(X_g)\}^2]$ of a square-integrable function $f$ of the covariates for the uncensored outcome, and which, for $\nu=\nu_t$, corresponds to the censoring-adjusted Brier score (Graf et al., 1999) and, averaged over $t\in[0,\tau]$, the integrated Brier score (\SM{S4}). Fitting the conditional survival function, rather than each target function separately, keeps the estimated effects temporally coherent.\\
\noindent \textbf{Aggregate effects.} For $r,s\in\{A,B\}$, let $\hat S_{r\mid s}(t):=n_s^{-1}\sum_{i=1}^{n_s}\hat S_r(t\mid X_{si})$ estimate $\mu_{r\mid s}(t)$. The plug-in aggregate effects are
\begin{equation}\label{eq:plugin}
\hat\Lambda(t):=\tfrac12\bigl\{\hat S_{A\mid A}(t)+\hat S_{A\mid B}(t)-\hat S_{B\mid A}(t)-\hat S_{B\mid B}(t)\bigr\},
\qquad
\hat\Gamma(t):=\tfrac12\bigl\{\hat S_{A\mid A}(t)+\hat S_{B\mid A}(t)-\hat S_{A\mid B}(t)-\hat S_{B\mid B}(t)\bigr\},
\end{equation}
which sum to $\hat\Delta(t):=\hat S_{A\mid A}(t)-\hat S_{B\mid B}(t)$ and require no coupling.\\
\noindent \textbf{Covariate-specific composition effects.} The empirical MSD coupling $\hat\pi^\star=(\hat\pi^\star_{ii'})$ solves the counterpart of Eq.~\eqref{eq:msd} for the two covariate samples, a discrete optimal transport problem, and is computed once for all time points, targets, and predictive models. With the empirical hybrid covariate vector $X_{\Omega(H)}(i,i')$, which takes its coordinates $j\in H$ from $X_{Ai}$ and the others from $X_{Bi'}$, and $\hat{\Sbar}_t:=\{\hat S_A(t\mid\cdot)+\hat S_B(t\mid\cdot)\}/2$, we compute
\begin{equation}\label{eq:allocation}
\hat m_t(H)
:=
\sum_{i=1}^{n_A}\sum_{i'=1}^{n_B}
\hat\pi^\star_{ii'}\,
\hat{\Sbar}_t\bigl(X_{\Omega(H)}(i,i')\bigr),
\qquad
\hat\Gamma_j(t)
:=
\sum_{H\subseteq[p]\setminus\{j\}}
\kappa_{|H|}
\bigl\{\hat m_t(H\cup\{j\})-\hat m_t(H)\bigr\},
\end{equation}
on a grid $0=t_0<t_1<\dots<t_K=\tau$. Since $\hat\pi^\star$ has marginals $(1/n_A,\dots,1/n_A)$ and $(1/n_B,\dots,1/n_B)$, $\sum_{j=1}^p\hat\Gamma_j(t)=\hat\Gamma(t)$. For a target $\nu$, we set $\hat\Gamma_{j,\nu}:=\sum_{k=0}^K\omega_{\nu,k}\hat\Gamma_j(t_k)$ with quadrature weights $\omega_{\nu,k}$; this is the allocation for the fitted target functions when the quadrature is exact, as for point masses on the grid and for the RMST of step-function predictions whose jumps lie on the grid, and an approximation otherwise (\SM{S5}).\\
\noindent \textbf{Exact and approximate allocations.} The exact allocation in Eq.~\eqref{eq:allocation} requires the coalition values for all $2^p$ subsets of $[p]$, each a sum over the pairs in the support of $\hat\pi^\star$ (Koh, 2026). For larger $p$, the Monte Carlo approximation $\hat\Gamma_j^{(R)}(t)$ averages the marginal contributions over $R$ independent uniform permutations of $[p]$ (Castro et al., 2009; Koh, 2026); it is unbiased for $\hat\Gamma_j(t)$, satisfies $\sum_{j=1}^p\hat\Gamma_j^{(R)}(t)=\hat\Gamma(t)$, and preserves temporal coherence when the same permutations are used at all grid points (\SM{S5}). In both cases, the hybrid covariate vectors do not depend on $t$, so that the fitted survival curves are evaluated once at each of them and reused for all grid points.\\
\noindent \textbf{Consistency.} For $t\in[0,\tau]$ and $g\in\{A,B\}$, we consider the conditions
\begin{enumerate}[label=(C\arabic*)]
\item \emph{Continuity.} $x\mapsto S_g(t\mid x)$ is continuous on $\mathcal{X}$.
\item \emph{Uniform consistency.} $\sup_{x\in\mathcal{X}\cap\mathcal{K}}|\hat S_g(t\mid x)-S_g(t\mid x)|\to0$ in probability for every compact set $\mathcal{K}\subset\mathbb{R}^p$.
\end{enumerate}
Limits are taken as $n_A,n_B\to\infty$.

\begin{proposition}[Consistency]
\label{prop:consistency}
\begin{enumerate}[label=(\roman*)]
\item Let $t\in[0,\tau]$. If (C2) holds at $t$ for $g\in\{A,B\}$, then $\hat\Lambda(t)\to\Lambda(t)$ and $\hat\Gamma(t)\to\Gamma(t)$ in probability. If, in addition, (C1) holds at $t$ for $g\in\{A,B\}$ and the MSD coupling is unique, then $\hat\Gamma_j(t)\to\Gamma_j(t)$ in probability for every $j\in[p]$.
\item Suppose that (C2) holds for $g\in\{A,B\}$ uniformly in $t$, that is, with the supremum also taken over $t\in[0,\tau]$. Then $\sup_{t\in[0,\tau]}|\hat\Lambda(t)-\Lambda(t)|\to0$ and $\sup_{t\in[0,\tau]}|\hat\Gamma(t)-\Gamma(t)|\to0$ in probability, and $\int\hat\Lambda\,\mathrm{d}\nu\to\Lambda_\nu$ and $\int\hat\Gamma\,\mathrm{d}\nu\to\Gamma_\nu$ in probability for every nonzero finite Borel measure $\nu$ on $[0,\tau]$. If, in addition, (C1) holds for $g\in\{A,B\}$ at every $t\in[0,\tau]$ and the MSD coupling is unique, then $\int\hat\Gamma_j\,\mathrm{d}\nu\to\Gamma_{j,\nu}$ in probability for every such $\nu$, and $\sup_{t\in[0,\tau]}|\hat\Gamma_j(t)-\Gamma_j(t)|\to0$ in probability if $t\mapsto S_g(t\mid x)$ is also continuous on $[0,\tau]$ for $g\in\{A,B\}$ and $x\in\mathcal{X}$.
\end{enumerate}
The proof is given in \SM{S5}.
\end{proposition}

\indent The integrals in (ii) are the plug-in effects computed from $\hat f_{A,\nu}$ and $\hat f_{B,\nu}$, and $\int\hat\Gamma_j\,\mathrm{d}\nu=\hat\Gamma_{j,\nu}$ when the quadrature is exact. Condition~(C2) concerns the hybrid covariate vectors as well as the observed ones; it holds, uniformly in $t$, for correctly specified Cox models under the conditions of Andersen and Gill (1982). The MSD coupling is unique, for example, when the covariates with $s_j>0$ have a joint density in either group (Brenier, 1991). The case of multiple MSD couplings and the Monte Carlo approximation, which is consistent if, in addition, $R\to\infty$, are treated in \SM{S5}.

\section{Simulation Studies}
\label{sec:simulation}

\subsection{Simulation Design}
\label{sec:simulation-design}

The simulation studies evaluate whether the estimators produce spurious attributions, how their errors change with the sample size, and how accurately they recover the effect curves with different predictive models. The parameter values and further details are given in \SM{S6}.\\
\noindent \textbf{Data generation.} The covariate vectors are four-dimensional and normally distributed, with a common covariance matrix and different means. The covariates $X_1$ and $X_2$ differ in mean between the groups and affect survival; $X_3$ has the same distribution in both groups and affects survival but is correlated with $X_1$; and $X_4$ differs in mean but does not affect survival. Because $P_B$ is a translation of $P_A$, the MSD coupling pairs $X_A$ with its translate, so that $X_{A3}=X_{B3}$ under the coupling and $\Gamma_3(t)=\Gamma_4(t)=0$ for every $t$; these two covariates thus check whether an estimator produces spurious attributions. In Scenario~1, the event times follow Weibull proportional hazards models with group-specific coefficients, under which $\Sbar_t$ is not additive (Proposition~\ref{prop:cox}). In Scenario~2, they follow log-normal accelerated failure time models with a quadratic effect of $X_1$ and an interaction between $X_1$ and $X_3$, so that the hazards are not proportional and a Cox model with main effects is misspecified. In both scenarios, the censoring times are exponential with a rate that depends on $X_1$, and about 20\% to 25\% of the subjects are censored before $\tau$. We consider $n_A=n_B\in\{500,2000\}$ with 1000 replications. The true effects are computed by Monte Carlo integration under the MSD coupling, and those on the RMST are their integrals over $[0,\tau]$ by Proposition~\ref{prop:coherence}.\\
\noindent \textbf{Estimators and summaries.} We compute the plug-in estimators of Section~\ref{sec:estimation} with three predictive models: a Cox model with main effects, which is correctly specified in Scenario~1 and misspecified in Scenario~2; gradient boosting with the negative log partial likelihood, which allows a nonlinear risk score but retains proportional hazards; and a random survival forest, which imposes neither; we refer to them as Cox, GBM, and RSF. The effects on the RMST are computed from the same fits. Since the effects are functions of time, we summarize the accuracy of an estimated curve, say $\hat\Gamma_j(t)$, by its time-averaged absolute bias and root mean squared error (RMSE) over $[0,\tau]$,
\begin{equation*}
\frac{1}{\tau}\int_0^\tau\bigl|\mathbb{E}\{\hat\Gamma_j(t)\}-\Gamma_j(t)\bigr|\,\mathrm{d}t
\quad\text{and}\quad
\biggl[\frac{1}{\tau}\int_0^\tau\mathbb{E}\bigl\{\hat\Gamma_j(t)-\Gamma_j(t)\bigr\}^2\,\mathrm{d}t\biggr]^{1/2},
\end{equation*}
and likewise for $\hat\Delta$, $\hat\Lambda$, and $\hat\Gamma$; unlike the bias of an effect on the RMST, the first does not let errors of opposite signs at different times cancel. These summaries, and the bias and the RMSE at $t\in\{\tau/3,2\tau/3,\tau\}$ and for the RMST, are tabulated in \SM{S6}. We also display the true curves $\Lambda(t)$ and $\Gamma_j(t)$ over $[0,\tau]$ together with the averages and the pointwise 2.5\% and 97.5\% quantiles of the estimated curves across replications.

\subsection{Simulation Results}
\label{sec:simulation-results}

\begin{figure}[!t]
\centering
\includegraphics[width=0.96\textwidth]{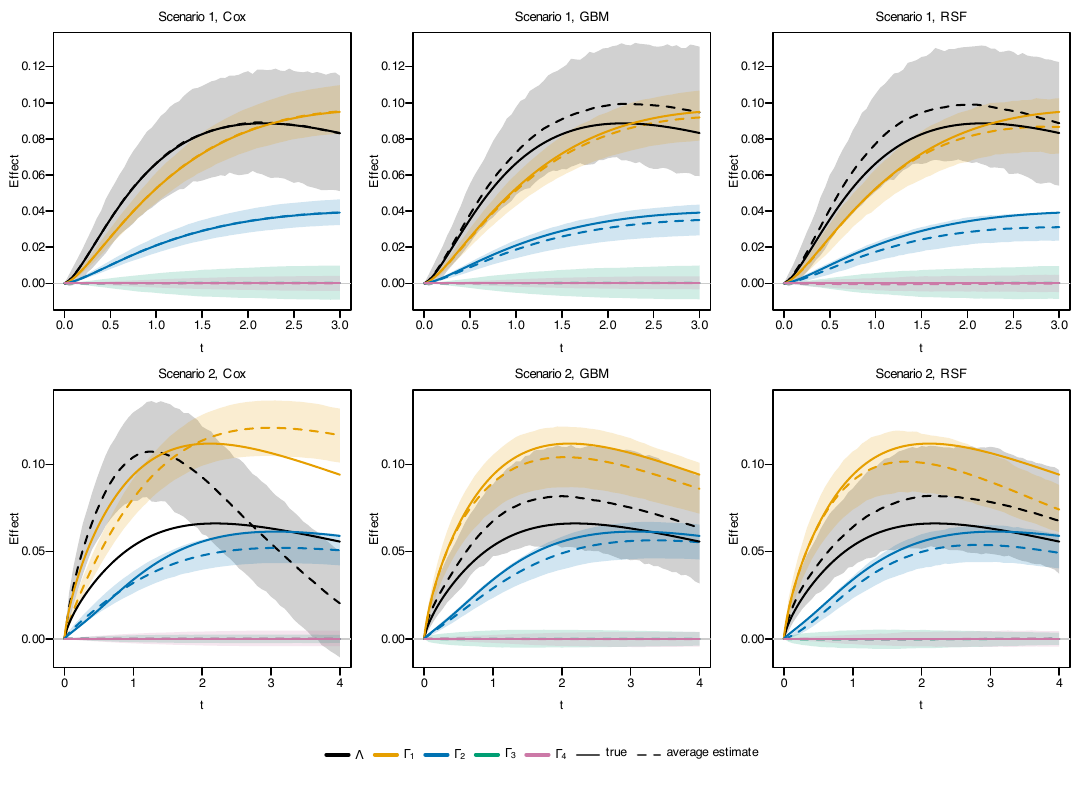}
\caption{True effect curves $\Lambda(t)$ and $\Gamma_j(t)$, $j\in[4]$ (solid), and the average (dashed) and pointwise 2.5\% and 97.5\% quantiles (bands) of the estimated curves across 1000 replications, by scenario and predictive model, with $n_A=n_B=2000$.}
\label{fig:sim-curves}
\end{figure}

\begin{table}[!t]
\centering
\caption{Time-averaged root mean squared error ($\times100$) of the estimated effect curves over $[0,\tau]$, by scenario, predictive model, and sample size per group (1000 replications).}
\label{tab:sim-rmse}
\small
\begin{tabular}{@{}lrrrrrr@{}}
\toprule
 & \multicolumn{3}{c}{$n_A=n_B=500$} & \multicolumn{3}{c}{$n_A=n_B=2000$} \\
\cmidrule(lr){2-4}\cmidrule(lr){5-7}
Effect & Cox & GBM & RSF & Cox & GBM & RSF \\
\midrule
\multicolumn{7}{@{}l}{\textit{Scenario 1}} \\
$\Delta$ & 2.7 & 2.8 & 2.8 & 1.4 & 1.4 & 1.5 \\
$\Lambda$ & 2.5 & 3.2 & 3.3 & 1.3 & 1.6 & 1.7 \\
$\Gamma$ & 1.5 & 1.9 & 2.4 & 0.8 & 0.9 & 1.2 \\
$\Gamma_1$ & 1.0 & 1.2 & 1.3 & 0.5 & 0.6 & 0.7 \\
$\Gamma_2$ & 0.6 & 0.8 & 1.1 & 0.3 & 0.4 & 0.6 \\
$\Gamma_3$ & 0.7 & 0.7 & 0.7 & 0.4 & 0.4 & 0.3 \\
$\Gamma_4$ & 0.3 & 0.3 & 0.3 & 0.1 & 0.1 & 0.2 \\
\addlinespace
\multicolumn{7}{@{}l}{\textit{Scenario 2}} \\
$\Delta$ & 3.6 & 3.0 & 3.0 & 2.6 & 1.6 & 1.7 \\
$\Lambda$ & 4.2 & 3.2 & 4.0 & 3.5 & 1.8 & 1.9 \\
$\Gamma$ & 1.8 & 2.3 & 3.5 & 1.3 & 1.6 & 2.1 \\
$\Gamma_1$ & 1.9 & 1.6 & 2.2 & 1.5 & 1.1 & 1.5 \\
$\Gamma_2$ & 1.0 & 1.1 & 1.5 & 0.8 & 0.7 & 0.8 \\
$\Gamma_3$ & 0.2 & 0.5 & 0.5 & 0.1 & 0.2 & 0.2 \\
$\Gamma_4$ & 0.4 & 0.3 & 0.3 & 0.2 & 0.2 & 0.2 \\
\bottomrule
\end{tabular}
\end{table}

Figure~\ref{fig:sim-curves} shows the estimated effect curves with $n_A=n_B=2000$, Table~\ref{tab:sim-rmse} the time-averaged RMSE for both sample sizes, and \SM{S6} further summaries.\\
\noindent \textbf{No spurious attributions.} With all three models and in both scenarios, the estimated curves of $\Gamma_3$ and $\Gamma_4$ are centered at zero, so that no part of the composition effect is attributed to a covariate that is identically distributed in the two groups but correlated with another covariate ($X_3$) or to one that does not affect survival ($X_4$); with $n_A=n_B=2000$, their time-averaged RMSE ($\times100$) is at most 0.4.\\
\noindent \textbf{Consistency.} For every effect and model, the time-averaged RMSE decreases as the sample size per group increases from 500 to 2000 (Table~\ref{tab:sim-rmse}). In Scenario~1, it roughly halves. In Scenario~2, the decrease is smaller for the Cox model with main effects, whose time-averaged RMSE ($\times100$) of $\hat\Lambda$ falls only from 4.2 to 3.5, than for GBM and RSF, for which it falls from 3.2 and 4.0 to 1.8 and 1.9.\\
\noindent \textbf{Accuracy with flexible models.} In Scenario~1, all three models recover the effect curves closely, the correctly specified Cox model slightly more accurately than GBM and RSF. In Scenario~2, GBM and RSF recover them closely, whereas the Cox model with main effects, which omits the nonlinear and interaction effects, does not capture the shape of $\Lambda(t)$ (Figure~\ref{fig:sim-curves}). The effects on the RMST, which are integrals of the same estimated curves, show the same patterns (\SM{S6}).

\section{Applications}
\label{sec:application}

\begin{figure}[!t]
\centering
\includegraphics[width=\textwidth]{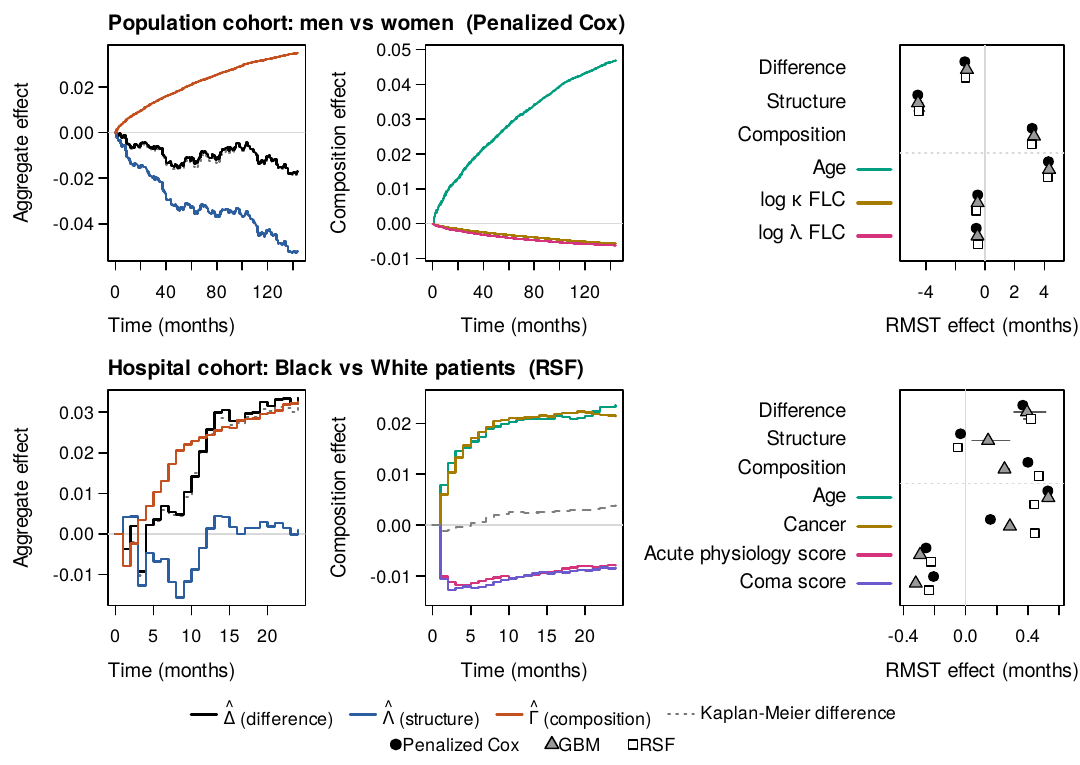}
\caption{Decomposition of the difference in survival in the applications. Left: $\hat\Delta(t)$, $\hat\Lambda(t)$, and $\hat\Gamma(t)$, with the Kaplan--Meier difference (dotted), from the predictive model with the smallest nested cross-validated integrated Brier score (in parentheses). Middle: $\hat\Gamma_j(t)$ of the covariates with the largest effects on the RMST (at most four), identified by the line keys in the right panels, and the sum over the other covariates (dashed). Right: effects on the RMST up to $\tau$ from the three predictive models, averaged over five fits with different random seeds; horizontal bars give their range.}
\label{fig:application}
\end{figure}

\begin{table}[!t]
\centering
\caption{Effects on the RMST up to $\tau$ (months) in the applications, averaged over five fits with different random seeds. $R^2_A$, $R^2_B$: relative reduction of the nested cross-validated integrated Brier score compared with the Kaplan--Meier estimator in groups $A$ and $B$. Largest $\hat\Gamma_j$: the two covariate-specific composition effects with the largest absolute values. $^*$Model with the smallest nested cross-validated integrated Brier score.}
\label{tab:application}
\small
\begin{tabular}{lrrrrrl}
\toprule
Model & $R^2_A$ & $R^2_B$ & $\hat\Delta$ & $\hat\Lambda$ & $\hat\Gamma$ & Largest $\hat\Gamma_j$ \\
\midrule
\multicolumn{7}{l}{\textit{Population cohort: men vs.\ women}: $n=3524/4347$, $\tau=144$ months, Kaplan--Meier difference $-$1.48} \\
Penalized Cox$^*$ & 0.25 & 0.28 & $-$1.37 & $-$4.55 & 3.18 & Age 4.28; log $\lambda$ FLC $-$0.60 \\
GBM & 0.25 & 0.28 & $-$1.22 & $-$4.53 & 3.30 & Age 4.32; log $\lambda$ FLC $-$0.51 \\
RSF & 0.24 & 0.27 & $-$1.33 & $-$4.49 & 3.15 & Age 4.24; log $\kappa$ FLC $-$0.60 \\
\addlinespace
\multicolumn{7}{l}{\textit{Hospital cohort: Black vs.\ White patients}: $n=1391/7190$, $\tau=24$ months, Kaplan--Meier difference 0.39} \\
Penalized Cox & 0.25 & 0.20 & 0.37 & $-$0.03 & 0.40 & Age 0.53; Acute physiology score $-$0.25 \\
GBM & 0.24 & 0.20 & 0.39 & 0.14 & 0.25 & Age 0.53; Coma score $-$0.32 \\
RSF$^*$ & 0.25 & 0.21 & 0.42 & $-$0.05 & 0.47 & Cancer 0.44; Age 0.44 \\
\bottomrule
\end{tabular}
\end{table}

\noindent \textbf{Data and analyses.} We apply the decomposition to two public data sets (\SM{S7}). The population cohort comprises residents of Olmsted County, Minnesota, aged 50 years or older, with serum free light chain (FLC) measurements (Dispenzieri et al., 2012); we compare men ($A$, $n_A=3524$) with women ($B$, $n_B=4347$), with age and the log-transformed $\kappa$ and $\lambda$ FLC concentrations as covariates and $\tau=144$ months. The hospital cohort comprises seriously ill adults hospitalized at five medical centers in the United States (Knaus et al., 1995); we compare Black ($A$, $n_A=1391$) with White ($B$, $n_B=7190$) patients, with nine baseline covariates, including age, cancer, and the acute physiology and coma scores, and $\tau=24$ months. In each group, we fit a penalized Cox model with an elastic-net penalty (Simon et al., 2011), GBM, and RSF, tuned by the cross-validated integrated Brier score and compared by nested cross-validation, and we average the effects over five fits with different random seeds.\\
\noindent \textbf{Results.} The three predictive models reduce the integrated Brier score of the Kaplan--Meier estimator by 20\% to 28\% and agree on the main features of the decompositions (Table~\ref{tab:application}). In the population cohort, the RMST up to 144 months is 1.5 months shorter for men than for women. This small difference combines a large structure effect of about $-4.5$ months, reflecting the higher mortality of men given age and FLC, with an opposing composition effect of about $3.2$ months that arises almost entirely from age, as the men are on average two years younger; both effects grow steadily over follow-up (Figure~\ref{fig:application}). These results agree with the higher adjusted mortality of men in the full cohort (Dispenzieri et al., 2012) and show that the age composition masks most of this disadvantage in the observed difference. Adding the estimated glomerular filtration rate as a covariate leaves the structure effect and the leading role of age unchanged (\SM{S7}).\\
\indent In the hospital cohort, the RMST up to 24 months is 0.4 months longer for Black than for White patients, mostly through a composition effect (0.25 to 0.47 months across the models), with a small structure effect ($-0.05$ to $0.14$). The composition effect combines contributions of opposite signs: the younger age and less frequent cancer of Black patients contribute positively (0.44 to 0.53 and 0.16 to 0.44 months), whereas their higher coma and acute physiology scores contribute negatively ($-0.32$ to $-0.21$ and $-0.29$ to $-0.22$). The contributions of the two scores appear within the first month, whereas those of age and cancer accumulate over the first months (Figure~\ref{fig:application}). Phillips et al. (1996) reported slightly better adjusted survival of Black patients in the same study, and Williams et al. (1995) found Black patients in intensive care units to be younger and more severely ill, with no difference in risk-adjusted hospital mortality. The decomposition is consistent with these findings and separates the opposing contributions of age, cancer, and illness severity to the observed difference.

\section{Discussion}
\label{sec:discussion}

We have proposed a model-agnostic decomposition of the difference in survival between two groups into a structure effect, due to the conditional survival functions, and a composition effect, due to the covariate distributions and divided into covariate-specific composition effects, as the Owen value of a time-indexed cooperative switching game. The decomposition is temporally coherent: because the coupling depends only on the covariates, a single coupling serves all time points, and the effects on the RMST and on any other target are integrals of the effect curves on the survival probability. Since the covariate-specific composition effects can depend on the coupling even under correctly specified Cox models, we use the MSD coupling, an optimal transport coupling that limits extrapolation of the predictive models. Finally, the decomposition is identified under conditionally independent censoring and can be estimated with any predictive model for the conditional survival function, and, under regularity conditions, its plug-in estimators are consistent uniformly over time when these models are uniformly consistent.\\
\indent In simulations under proportional hazards and under accelerated failure time models with nonlinear effects, the estimators with a Cox model, gradient boosting, and a random survival forest show no spurious attributions, consistency, and accuracy with flexible models. In the applications, we decompose the difference in survival over 12 years between men and women in a population-based cohort (Dispenzieri et al., 2012) and over 2 years between Black and White patients among seriously ill hospitalized adults (Knaus et al., 1995).\\
\indent Future research includes a causal interpretation of the effects under additional assumptions, such as no unmeasured confounding (Jackson and VanderWeele, 2018); extensions to time-varying covariates, competing risks, and left truncation; and inference for the effects, for example by doubly robust estimators (Westling et al., 2024) or the bootstrap. Another direction is the comparison of more than two groups, for example of each group with a common reference group. Together, these extensions would broaden the range of studies in which differences in survival can be decomposed.

\section*{Supplementary Materials}

The Supplementary Materials, which follow the references, give the identification result, the derivation of the Owen payoffs, the proofs of Propositions~\ref{prop:coherence}--\ref{prop:consistency} and of the IPCW risk identity, further details on the predictive models and the computations over a time grid, the settings of the simulation studies, and the details and additional results of the applications.


\section*{Funding}

This work was supported by the National Research Foundation of Korea (NRF) grant funded by the Korean government (MSIT) (RS-2026-25477838).


\clearpage
\setcounter{equation}{0}
\setcounter{table}{0}
\setcounter{figure}{0}
\renewcommand{\theequation}{S\arabic{equation}}
\renewcommand{\thetable}{S\arabic{table}}
\renewcommand{\thefigure}{S\arabic{figure}}
\renewcommand{\theHequation}{S\arabic{equation}}
\renewcommand{\theHtable}{S\arabic{table}}
\renewcommand{\theHfigure}{S\arabic{figure}}
\fancyhead[LO]{Supplementary Materials}

\begin{center}
{\LARGE\sc Supplementary Materials}\\[6pt]
{\large A Temporally Coherent Model-Agnostic Decomposition of the Difference in Survival}
\end{center}
\addcontentsline{toc}{section}{Supplementary Materials}

\section*{Overview}

\indent We use the notation of the main text. Section~S1 establishes identification under right censoring, Section~S2 derives the Owen payoffs and properties~(i)--(iv) and proves Proposition~1, and Section~S3 proves Proposition~2. Section~S4 describes the predictive models and the IPCW risk, Section~S5 gives the computations over a time grid and proves Proposition~3, Section~S6 gives the details of the simulation studies, and Section~S7 those of the applications.\\

\section*{S1. Identification}

\mtresult{Lemma S1 (Identification).}
\textit{Under (A1) and (A2), for $g\in\{A,B\}$, $P_g$-almost every $x$, and $t\in(0,\tau]$ with $S_g(t-\mid x)>0$,}
\begin{equation}\label{eq:s-identification}
\Theta_g(\mathrm{d}t\mid x)
=\frac{\Pr(\tilde T_g\in\mathrm{d}t,\delta_g=1\mid X_g=x)}{\Pr(\tilde T_g\ge t\mid X_g=x)}.
\end{equation}
\textit{Consequently, $S_g(t\mid x)$ is identified for $t\in[0,\tau]$, and $f_{g,\nu}$ and $\mu_{g,\nu}$ are identified for every nonzero finite Borel measure $\nu$ on $[0,\tau]$.}

\begin{proof}
\indent Since $\delta_g=\ind(T_g\le C_g)$, the event $\{\tilde T_g\in\mathrm{d}t,\delta_g=1\}$ equals $\{T_g\in\mathrm{d}t,C_g\ge t\}$, and $\{\tilde T_g\ge t\}$ equals $\{T_g\ge t,C_g\ge t\}$. By (A1),
\begin{gather*}
\Pr(\tilde T_g\in\mathrm{d}t,\delta_g=1\mid X_g=x)=\Pr(T_g\in\mathrm{d}t\mid X_g=x)\,G_g(t-\mid x),
\\
\Pr(\tilde T_g\ge t\mid X_g=x)=S_g(t-\mid x)\,G_g(t-\mid x).
\end{gather*}
By (A2), $G_g(t-\mid x)\ge G_g(\tau\mid x)\ge\eta_0>0$ for $t\le\tau$, so the ratio of the two expressions is $\Pr(T_g\in\mathrm{d}t\mid X_g=x)/S_g(t-\mid x)=\Theta_g(\mathrm{d}t\mid x)$, which proves \eqref{eq:s-identification}. Since $S_g(\cdot\mid x)$ is the product integral of $\Theta_g(\cdot\mid x)$ \citep{andersenetal1993}, $S_g(t\mid x)$ is identified for $t\in[0,\tau]$; if $S_g(\cdot\mid x)$ reaches zero at $u_0\le\tau$, it is determined on $[0,u_0)$ by \eqref{eq:s-identification} and vanishes from $u_0$ on.\\
\indent For the targets, $b_\nu(s)=\int_{[0,\tau]}\ind(t<s)\,\nu(\mathrm{d}t)$, and $(t,s)\mapsto\ind(t<s)$ is jointly Borel measurable and nonnegative. By Tonelli's theorem, $\mathbb{E}\{b_\nu(T_g)\mid X_g=x\}=\int_{[0,\tau]}\Pr(T_g>t\mid X_g=x)\,\nu(\mathrm{d}t)=\int_{[0,\tau]}S_g(t\mid x)\,\nu(\mathrm{d}t)$, which is Eq.~(1) of the main text, and $\mu_{g,\nu}$ follows by a further application of Tonelli's theorem. Both involve $S_g$ only on $[0,\tau]$ and are therefore identified.
\end{proof}

\section*{S2. Owen Payoffs and Proof of Proposition~1}

\indent For a game $(N,v)$ with the partition $\mathcal{P}=\{U_M,U_C\}$, the Owen value \citep{owen1977} of a player $i$ in the union $U$ is
\begin{equation*}
\operatorname{Ow}_i(N,v,\mathcal{P})
=\frac12\sum_{\mathcal{R}}\,\sum_{T\subseteq U\setminus\{i\}}\frac{|T|!\,(|U|-|T|-1)!}{|U|!}\bigl\{v(\mathcal{R}\cup T\cup\{i\})-v(\mathcal{R}\cup T)\bigr\},
\end{equation*}
where $\mathcal{R}$ is either empty or the other union. It is a linear function of $v$.

\mtresult{Lemma S2 (Owen payoffs and properties).}
\textit{For every coupling $\pi$, the Owen payoffs of $M$ and $C_j$ in $(N,v_t^\pi)$ are given by Eqs.~(3) and~(4) of the main text, and those in $(N,v_\nu^\pi)$ by the same equations with $d_t$ and $\Sbar_t$ replaced by $d_\nu$ and $\fbar_\nu$. Properties~(i)--(iv) of Section~2.2.3 of the main text hold.}

\begin{proof}
\indent We give the proof for $(N,v_t^\pi)$; that for $(N,v_\nu^\pi)$ is identical with $f_{g,\nu}$ in place of $S_g(t\mid\cdot)$. Let $m^g(H):=\mathbb{E}_\pi\{S_g(t\mid X_{\Omega(H)})\}$ for $g\in\{A,B\}$ and $H\subseteq[p]$. Since $X_{\Omega(\emptyset)}=X_B$ and $X_{\Omega([p])}=X_A$, $v_t^\pi(\{M\})=\mu_{A\mid B}(t)-S_B(t)$, $v_t^\pi(U_C)=\mu_{B\mid A}(t)-S_B(t)$, and $v_t^\pi(N)=\mu_{A\mid A}(t)-S_B(t)$, with $\mu_{r\mid s}$ as in Section~2.2.1 of the main text. The payoff of $M$ is therefore $\tfrac12\{v_t^\pi(\{M\})-v_t^\pi(\emptyset)\}+\tfrac12\{v_t^\pi(N)-v_t^\pi(U_C)\}=\Lambda(t)$. For $C_j$, the term with $\mathcal{R}=\emptyset$ is the Shapley value of $C_j$ in the game $H\mapsto m^B(H)$, and that with $\mathcal{R}=U_M$ is its Shapley value in $H\mapsto m^A(H)$, the constant $S_B(t)$ cancelling in both; their average is Eq.~(4).\\
\indent \textit{(i)} By the efficiency of the Shapley value, $\sum_{j=1}^p\Gamma_j^\pi(t)=\tfrac12\{m^A([p])-m^A(\emptyset)+m^B([p])-m^B(\emptyset)\}=\Gamma(t)$, and $\Lambda(t)+\Gamma(t)=v_t^\pi(N)-v_t^\pi(\emptyset)=\Delta(t)$; likewise for $(N,v_\nu^\pi)$.\\
\indent \textit{(ii)} $\Lambda_\nu$ and $\Gamma_\nu$ do not involve $\pi$. If $\fbar_\nu(x)=a_0+\sum_{l=1}^p\psi_l(x_l)$ for $x\in\mathcal{X}$, each $\psi_l$ is bounded because $\fbar_\nu$ is. The hybrid covariate vectors $X_{\Omega(H\cup\{j\})}$ and $X_{\Omega(H)}$ take values in $\mathcal{X}$ and differ only in coordinate $j$, so the marginal contribution of $C_j$ at $H$ is $\mathbb{E}_{P_A}\{\psi_j(X_j)\}-\mathbb{E}_{P_B}\{\psi_j(X_j)\}$ for every $H$, and $\sum_{H\subseteq[p]\setminus\{j\}}\kappa_{|H|}=1$.\\
\indent \textit{(iii)} Since $\nu$ is concentrated on $[0,t_\nu]$, $d_\nu(x)=0$ whenever $S_A(t\mid x)=S_B(t\mid x)$ for $t\in[0,t_\nu]$, so that $\Lambda_\nu=0$. If $P_A=P_B$, the coupling with $X_A=X_B$ attains the minimum value zero in Eq.~(5) of the main text, so that every MSD coupling has $X_{Aj}=X_{Bj}$ almost surely for $j\in J$; for $j\notin J$, both coordinates equal the same constant almost surely. Hence $X_{\Omega(H)}=X_A$ almost surely for every $H$, and every marginal contribution vanishes.\\
\indent \textit{(iv)} Exchanging the groups replaces $d_\nu$ by $-d_\nu$, leaves $\fbar_\nu$ unchanged, and exchanges $P_A$ and $P_B$, which reverses the signs of $\Lambda_\nu$ and $\Gamma_\nu$. Since the criterion in Eq.~(5) of the main text is symmetric in the two groups, the law of $(X_B,X_A)$ under the MSD coupling is an MSD coupling for the exchanged groups, and it is the one used under the conditions of property~(iv). Under it, the hybrid covariate vector for $H$ is the original $X_{\Omega([p]\setminus H)}$, so that the marginal contribution of $C_j$ at $H$ is minus the original one at $[p]\setminus(H\cup\{j\})$. Since $\kappa_k=\kappa_{p-1-k}$, the sign of $\Gamma_{j,\nu}$ is reversed.
\end{proof}

\begin{proof}[Proof of Proposition~1]
\indent Since $t\mapsto S_g(t\mid x)$ is right-continuous for every $x$ and $x\mapsto S_g(t\mid x)$ is measurable for every $t$, $(t,x)\mapsto S_g(t\mid x)$ is jointly measurable, and $S_{g(\mathcal{S})}(t\mid X_{\Omega(H(\mathcal{S}))})$ is jointly measurable in $t$ and the underlying sample point and bounded by one. Because $\nu$ is finite, Fubini's theorem and Eq.~(1) of the main text give
\begin{equation*}
\mathbb{E}_\pi\bigl\{f_{g(\mathcal{S}),\nu}(X_{\Omega(H(\mathcal{S}))})\bigr\}
=\int_{[0,\tau]}\mathbb{E}_\pi\bigl\{S_{g(\mathcal{S})}\bigl(t\mid X_{\Omega(H(\mathcal{S}))}\bigr)\bigr\}\,\nu(\mathrm{d}t),
\end{equation*}
and $\mu_{B,\nu}=\int_{[0,\tau]}S_B(t)\,\nu(\mathrm{d}t)$, so that $v_\nu^\pi(\mathcal{S})=\int_{[0,\tau]}v_t^\pi(\mathcal{S})\,\nu(\mathrm{d}t)$, where $t\mapsto v_t^\pi(\mathcal{S})$ is measurable and bounded by one in absolute value. Since the Owen value is linear in the characteristic function, $\operatorname{Ow}_i(N,v_\nu^\pi,\mathcal{P})=\int_{[0,\tau]}\operatorname{Ow}_i(N,v_t^\pi,\mathcal{P})\,\nu(\mathrm{d}t)$ for every $i\in N$. By Lemma~S2, this gives the identities for $\Lambda_\nu$ and $\Gamma_{j,\nu}^\pi$, and summing the latter over $j$ gives that for $\Gamma_\nu$.
\end{proof}

\section*{S3. Proof of Proposition~2}

\begin{proof}[Proof of Proposition~2]
\indent Let $c_g:=\Theta_{0g}(t)$, so that $c_A>0$ and $S_g(t\mid x)=\exp\{-c_g\exp(x^\top\beta_g)\}$. A twice continuously differentiable function on an open box is additive if and only if all of its mixed second-order partial derivatives vanish identically. For $h(x):=\exp\{-c\exp(x^\top\beta)\}$ with $u:=x^\top\beta$,
\begin{equation*}
\frac{\partial^2 h}{\partial x_j\partial x_k}(x)
=\beta_j\beta_k\,w_c(u),
\qquad
w_c(u):=c\,e^{u}\bigl(c\,e^{u}-1\bigr)\exp\bigl(-c\,e^{u}\bigr),
\end{equation*}
so that
\begin{equation*}
\frac{\partial^2\Sbar_t}{\partial x_j\partial x_k}(x)
=\tfrac12\bigl\{\beta_{Aj}\beta_{Ak}\,w_{c_A}(x^\top\beta_A)+\beta_{Bj}\beta_{Bk}\,w_{c_B}(x^\top\beta_B)\bigr\}.
\end{equation*}
Since $\beta_A$ is not a scalar multiple of $\beta_B$, there exists $e\in\mathbb{R}^p$ with $e^\top\beta_B=0$ and $e^\top\beta_A\neq0$. Along the line $x_0+ae$, $a\in\mathbb{R}$, the second term is constant, whereas the first equals $\beta_{Aj}\beta_{Ak}\,w_{c_A}(x_0^\top\beta_A+a\,e^\top\beta_A)$, which is not constant in $a$ because $w_{c_A}$ vanishes only at $-\log c_A$ and $e^\top\beta_A\neq0$. The mixed partial derivative is therefore not identically zero on $\mathbb{R}^p$, and, being real analytic, it is not identically zero on any open subset. If $\mathcal{X}$ has a nonempty interior, $\Sbar_t$ is therefore not additive on $\mathcal{X}$.
\end{proof}

\section*{S4. Predictive Models and the IPCW Risk}

\noindent \textbf{Predictive models.} The decomposition requires a fitted conditional survival function $\hat S_g(t\mid x)$ that is a survival function in $t$ for every $x$. For Cox-type models with a fitted risk score $\hat\xi_g(x)$, the Breslow estimator \citep{breslow1972} gives
\begin{equation}\label{eq:s-breslow}
\hat\Theta_{0g}(t)
:=
\sum_{i:\,\tilde T_{gi}\le t}
\frac{\delta_{gi}}{\sum_{i':\,\tilde T_{gi'}\ge\tilde T_{gi}}\exp\{\hat\xi_g(X_{gi'})\}},
\qquad
\hat S_g(t\mid x):=\exp\bigl[-\hat\Theta_{0g}(t)\exp\{\hat\xi_g(x)\}\bigr],
\end{equation}
where $\hat\xi_g(x)=x^\top\hat\beta_g$ for the Cox model \citep{cox1972}, possibly with an elastic-net penalty \citep{simonetal2011}, an ensemble of regression trees for gradient boosting with the negative log partial likelihood \citep{friedman2001,ridgeway1999}, and the output of a neural network for DeepSurv \citep{katzmanetal2018}. Random survival forests \citep{ishwaranetal2008} give $\hat S_g(t\mid x):=\exp\{-\hat\Theta_g(t\mid x)\}$, where $\hat\Theta_g(t\mid x)$ is the average over trees of the Nelson--Aalen estimator \citep{nelson1972,aalen1978} in the terminal node containing $x$. Parametric models fitted by maximum likelihood and discrete-time hazard models also qualify.\\
\noindent \textbf{IPCW risk.} For a target $\nu$, let
\begin{equation}\label{eq:s-ipcw-weight}
W_{g,\nu}
:=
\frac{\delta_g\,\ind(\tilde T_g\le t_\nu)}{G_g(\tilde T_g-\mid X_g)}
+
\frac{\ind(\tilde T_g>t_\nu)}{G_g(t_\nu\mid X_g)},
\end{equation}
which is positive only if $Y_{g,\nu}$ is observed. The IPCW risk of a function $f$ of the covariates is the average of $\hat W_{gi,\nu}\{b_\nu(\tilde T_{gi})-f(X_{gi})\}^2$ over the subjects of group $g$, with $G_g$ estimated by the Kaplan--Meier estimator \citep{kaplanmeier1958} of the censoring times or by a censoring regression model.

\mtresult{Lemma S3 (IPCW risk identity).}
\textit{Under (A1) and (A2),}
\begin{equation*}
\mathbb{E}\bigl[W_{g,\nu}\{b_\nu(\tilde T_g)-f(X_g)\}^2\bigr]
=
\mathbb{E}\bigl[\{Y_{g,\nu}-f(X_g)\}^2\bigr]
\end{equation*}
\textit{for every measurable function $f$ with $\mathbb{E}\{f(X_g)^2\}<\infty$.}

\begin{proof}
\indent We write $T=T_g$, $C=C_g$, $U=\tilde T_g$, $\delta=\delta_g$, $X=X_g$, $G=G_g$, $W=W_{g,\nu}$, and $Y=Y_{g,\nu}=b_\nu(T)$. By (A2), $0\le W\le1/\eta_0$, and both sides are finite because $b_\nu$ is bounded and $\mathbb{E}\{f(X)^2\}<\infty$. It suffices to show that $\mathbb{E}[W\{b_\nu(U)-f(X)\}^2\mid T,X]=\{Y-f(X)\}^2$ almost surely.\\
\indent \textit{Case $T\le t_\nu$.} Then $U\le t_\nu$, so $\ind(U>t_\nu)=0$ and $\delta\,\ind(U\le t_\nu)=\delta=\ind(C\ge T)$; on $\{\delta=1\}$, $U=T$ and $b_\nu(U)=Y$. Hence $W\{b_\nu(U)-f(X)\}^2=\ind(C\ge T)\{Y-f(X)\}^2/G(T-\mid X)$, and $\Pr(C\ge T\mid T,X)=G(T-\mid X)$ by (A1).\\
\indent \textit{Case $T>t_\nu$.} Then $\delta\,\ind(U\le t_\nu)=0$, because $U\le t_\nu<T$ implies $U=C<T$ and hence $\delta=0$, and $\ind(U>t_\nu)=\ind(C>t_\nu)$. On $\{U>t_\nu\}$, $\nu$ is concentrated on $[0,t_\nu]\subset[0,U)\cap[0,T)$, so that $b_\nu(U)=\nu([0,\tau])=Y$. Hence $W\{b_\nu(U)-f(X)\}^2=\ind(C>t_\nu)\{Y-f(X)\}^2/G(t_\nu\mid X)$, and $\Pr(C>t_\nu\mid T,X)=G(t_\nu\mid X)$ by (A1).
\end{proof}

\indent For $\nu=\nu_t$, $b_\nu(U)=\ind(U>t)$, and the IPCW risk of $f=\hat S_g(t\mid\cdot)$ is, up to the convention for the weights of observed events, the censoring-adjusted Brier score of \citet{grafetal1999}; its integral over $t\in[0,\tau]$, divided by $\tau$, is the integrated Brier score. For the RMST, $t_\nu=\tau$, $b_\nu(U)=\min(U,\tau)$, and $W_{g,\nu}$ is the weight of \citet{tianetal2014}.\\

\section*{S5. Computations over a Time Grid and Proof of Proposition~3}

\noindent \textbf{Quadrature.} For a target $\nu$, let $\hat f_{g,\nu}^K(x):=\sum_{k=0}^K\omega_{\nu,k}\hat S_g(t_k\mid x)$ denote the grid-based target function. It equals $\hat f_{g,\nu}(x)=\int_{[0,\tau]}\hat S_g(t\mid x)\,\nu(\mathrm{d}t)$ when the quadrature is exact: for $\nu=\nu_{t_k}$, with $\omega_{\nu,k'}=\ind(k'=k)$, and for the RMST when $t\mapsto\hat S_g(t\mid x)$ is a right-continuous step function whose jumps in $(0,\tau)$ all lie on the grid, as for Eq.~\eqref{eq:s-breslow} and random survival forests with the grid formed by the observed times, with $\omega_{\nu,k}=t_{k+1}-t_k$ for $k<K$ and $\omega_{\nu,K}=0$. Otherwise, a quadrature rule suited to $\nu$, such as the trapezoidal rule for the RMST, gives an approximation.\\
\noindent \textbf{Exact allocation.} Let $\hat m_\nu(H):=\sum_{k=0}^K\omega_{\nu,k}\hat m_{t_k}(H)$, which is the coalition value in Eq.~(7) of the main text with $\hat{\Sbar}_t$ replaced by $(\hat f_{A,\nu}^K+\hat f_{B,\nu}^K)/2$. Since the Shapley formula is linear in the coalition values,
\begin{equation*}
\hat\Gamma_{j,\nu}=\sum_{k=0}^K\omega_{\nu,k}\hat\Gamma_j(t_k)
=\sum_{H\subseteq[p]\setminus\{j\}}\kappa_{|H|}\bigl\{\hat m_\nu(H\cup\{j\})-\hat m_\nu(H)\bigr\},
\end{equation*}
which is the allocation computed directly from $\hat f_{g,\nu}^K$, and hence from $\hat f_{g,\nu}$ when the quadrature is exact; this is the empirical counterpart of Proposition~1. Since $\hat\pi^\star$ has row sums $1/n_A$ and column sums $1/n_B$, $\hat m_t([p])=\{\hat S_{A\mid A}(t)+\hat S_{B\mid A}(t)\}/2$ and $\hat m_t(\emptyset)=\{\hat S_{A\mid B}(t)+\hat S_{B\mid B}(t)\}/2$, so that $\hat m_t([p])-\hat m_t(\emptyset)=\hat\Gamma(t)$ and, by the efficiency of the Shapley value, $\sum_{j=1}^p\hat\Gamma_j(t)=\hat\Gamma(t)$.\\
\noindent \textbf{Monte Carlo approximation.} For independent uniformly distributed permutations $\rho_1,\dots,\rho_R$ of $[p]$, shared across grid points, let $\operatorname{Pre}_j(\rho)$ denote the set of covariates preceding $j$ in $\rho$, and
\begin{equation*}
\hat\Gamma_j^{(R)}(t_k)
:=
\frac1R\sum_{q=1}^R
\Bigl\{
\hat m_{t_k}\bigl(\operatorname{Pre}_j(\rho_q)\cup\{j\}\bigr)
-\hat m_{t_k}\bigl(\operatorname{Pre}_j(\rho_q)\bigr)
\Bigr\},
\qquad
\hat\Gamma_{j,\nu}^{(R)}:=\sum_{k=0}^K\omega_{\nu,k}\hat\Gamma_j^{(R)}(t_k).
\end{equation*}
Since $\Pr\{\operatorname{Pre}_j(\rho)=H\}=\kappa_{|H|}$ for $H\subseteq[p]\setminus\{j\}$, $\hat\Gamma_j^{(R)}(t_k)$ is unbiased for $\hat\Gamma_j(t_k)$ for every $R$ \citep{castroetal2009}. Within one permutation, the marginal contributions telescope to $\hat m_{t_k}([p])-\hat m_{t_k}(\emptyset)=\hat\Gamma(t_k)$, so that $\sum_{j=1}^p\hat\Gamma_j^{(R)}(t_k)=\hat\Gamma(t_k)$ and $\sum_{j=1}^p\hat\Gamma_{j,\nu}^{(R)}=\hat\Gamma_\nu$ for every $R$. Because the permutations are shared, $\hat\Gamma_{j,\nu}^{(R)}$ is the Monte Carlo approximation computed directly from $\hat m_\nu$ with the same permutations.

\noindent \textbf{Proof of Proposition~3.} Let $\hat P_g$ denote the empirical distribution of $X_{g1},\dots,X_{gn_g}$, so that $\hat\pi^\star$ is a coupling of $\hat P_A$ and $\hat P_B$ that minimizes the empirical counterpart of Eq.~(5) of the main text, in which $s_j$ and $J$ are computed from the sample variances; any minimizer may be selected. For $H\subseteq[p]$, let $\Omega_H:\mathbb{R}^p\times\mathbb{R}^p\to\mathbb{R}^p$ map $(x,y)$ to the vector whose $j$th coordinate is $x_j$ if $j\in H$ and $y_j$ otherwise, so that $X_{\Omega(H)}=\Omega_H(X_A,X_B)$ and $\hat m_t(H)=\int\hat{\Sbar}_t\circ\Omega_H\,\mathrm{d}\hat\pi^\star$ in Eq.~(7) of the main text. Let $m_t(H):=\int\Sbar_t\circ\Omega_H\,\mathrm{d}\pi^\star$, so that, by Eq.~(4) of the main text, $\Gamma_j(t)=\sum_{H\subseteq[p]\setminus\{j\}}\kappa_{|H|}\{m_t(H\cup\{j\})-m_t(H)\}$. Limits are taken as $n_A,n_B\to\infty$. Suprema of random quantities are assumed to be measurable; otherwise, probabilities are interpreted as outer probabilities. No independence between $\hat S_g$ and $\hat\pi^\star$ is required, because the bounds below hold for every realization of the data.

\begin{proof}[Proof of Proposition~3]
\indent \textit{Step 1: the empirical MSD coupling.} For $j\notin J$, $X_{Aj}$ and $X_{Bj}$ are almost surely constant, so that a coupling is determined by the joint distribution of the coordinates in $J$; their sample variances vanish almost surely, and those of the coordinates in $J$ are eventually positive almost surely, so that the empirical index set equals $J$ eventually. We may therefore assume that $J=[p]$. Let $D:=\operatorname{diag}(s_1^{-1},\dots,s_p^{-1})$, let $\hat D$ be its empirical counterpart, which converges to $D$ almost surely by the strong law of large numbers because $P_A$ and $P_B$ have finite second moments, and write $E\otimes E$ for the map $(x,y)\mapsto(Ex,Ey)$. Because $\hat D\otimes\hat D$ is a bijection that maps couplings of $\hat P_A$ and $\hat P_B$ to couplings of $\hat Q_g:=\hat D_\#\hat P_g$, $g\in\{A,B\}$, and the empirical criterion of a coupling $\pi$ equals $\int c\,\mathrm{d}\{(\hat D\otimes\hat D)_\#\pi\}$, the measure $\tilde\pi:=(\hat D\otimes\hat D)_\#\hat\pi^\star$ is an optimal coupling of $\hat Q_A$ and $\hat Q_B$ for the cost $c(x,y):=\|x-y\|^2$; likewise, the $c$-optimal couplings of $Q_g:=D_\#P_g$ are the images of the MSD couplings under $D\otimes D$. By Varadarajan's theorem \citep{varadarajan1958}, $\hat P_g\to P_g$ weakly almost surely, and, since $\hat D\to D$ and $\int\|x\|\,\hat P_g(\mathrm{d}x)$ converges, $\int h\,\mathrm{d}\hat Q_g\to\int h\,\mathrm{d}Q_g$ for every bounded Lipschitz function $h$, so that $\hat Q_g\to Q_g$ weakly almost surely. Moreover, $\int c\,\mathrm{d}\tilde\pi\le2\int\|x\|^2\hat Q_A(\mathrm{d}x)+2\int\|y\|^2\hat Q_B(\mathrm{d}y)$, which converges almost surely to a finite limit. By the stability of optimal transport \citep[Theorem~5.20]{villani2009}, almost surely every subsequence of $(\tilde\pi)$ has a further subsequence that converges weakly to a $c$-optimal coupling of $Q_A$ and $Q_B$. If $\pi^\star$ is unique, this coupling is $(D\otimes D)_\#\pi^\star$, so that $\tilde\pi\to(D\otimes D)_\#\pi^\star$ weakly almost surely. For a bounded function $h$ on $\mathbb{R}^{2p}$ with Lipschitz constant $L_h$,
\begin{multline*}
\Bigl|\int h\,\mathrm{d}\hat\pi^\star-\int h\,\mathrm{d}\pi^\star\Bigr|
\le L_h\,\|\hat D^{-1}-D^{-1}\|\int\|z\|\,\tilde\pi(\mathrm{d}z)\\
+\Bigl|\int h\circ(D^{-1}\otimes D^{-1})\,\mathrm{d}\tilde\pi-\int h\circ(D^{-1}\otimes D^{-1})\,\mathrm{d}\bigl\{(D\otimes D)_\#\pi^\star\bigr\}\Bigr|,
\end{multline*}
where $\|\cdot\|$ is the operator norm and $\int\|z\|\,\tilde\pi(\mathrm{d}z)$ is bounded almost surely. Both terms tend to zero, so that $\hat\pi^\star\to\pi^\star$ weakly almost surely.\\
\indent \textit{Step 2: the true survival functions under the empirical distributions.} Let $\mathcal{Y}:=\prod_{j=1}^p\mathcal{X}_{Aj}\times\prod_{j=1}^p\mathcal{X}_{Bj}$, a closed set on which $\pi^\star$ and, almost surely, $\hat\pi^\star$ are concentrated, and note that $\Omega_H(\mathcal{Y})\subseteq\mathcal{X}$. Let $\mathcal{E}_0$ be an event of probability one on which the sample points lie in the supports of $P_A$ and $P_B$ and, if $\pi^\star$ is unique, $\hat\pi^\star\to\pi^\star$ weakly. Let $a_H(t):=\int\Sbar_t\circ\Omega_H\,\mathrm{d}\hat\pi^\star$, so that $m_t(H)=\int\Sbar_t\circ\Omega_H\,\mathrm{d}\pi^\star$ is its population counterpart. If (C1) holds at $t$, then $\Sbar_t\circ\Omega_H$ is bounded and continuous on $\mathcal{Y}$ and, by the Tietze extension theorem, agrees on $\mathcal{Y}$ with a bounded continuous function on $\mathbb{R}^{2p}$. Hence, if $\pi^\star$ is unique, $a_H(t)\to m_t(H)$ on $\mathcal{E}_0$ for every $t$ at which (C1) holds; the event $\mathcal{E}_0$ does not depend on $t$. Similarly, for $r,s\in\{A,B\}$, let $F_{r\mid s}(t):=\int S_r(t\mid x)\,\hat P_s(\mathrm{d}x)$; by the strong law of large numbers, $F_{r\mid s}(t)\to\mu_{r\mid s}(t)$ almost surely for every $t$, without uniqueness or (C1).\\
\indent \textit{Step 3: estimation error.} On $\mathcal{E}_0$, the hybrid covariate vectors of the sample lie in $\mathcal{X}$. Since $\|\Omega_H(x,y)\|^2\le\|x\|^2+\|y\|^2$, the event $\{\|\Omega_H(x,y)\|\ge b\}$ implies $\|x\|\ge b/\sqrt2$ or $\|y\|\ge b/\sqrt2$, and the marginals of $\hat\pi^\star$ are $\hat P_A$ and $\hat P_B$. Since $\hat{\Sbar}_t$ and $\Sbar_t$ take values in $[0,1]$, for $\mathcal{K}_b:=\{x:\|x\|\le b\}$, $\mathcal{T}_b:=\hat P_A(\{x:\|x\|\ge b/\sqrt2\})+\hat P_B(\{x:\|x\|\ge b/\sqrt2\})$, and $r,s\in\{A,B\}$,
\begin{gather*}
\bigl|\hat m_t(H)-a_H(t)\bigr|
\le\sup_{x\in\mathcal{X}\cap \mathcal{K}_b}\bigl|\hat{\Sbar}_t(x)-\Sbar_t(x)\bigr|+\mathcal{T}_b,
\\
\bigl|\hat S_{r\mid s}(t)-F_{r\mid s}(t)\bigr|
\le\sup_{x\in\mathcal{X}\cap \mathcal{K}_b}\bigl|\hat S_r(t\mid x)-S_r(t\mid x)\bigr|+\mathcal{T}_b.
\end{gather*}
Given $\varepsilon>0$, choose $b$ with $P_g(\{x:\|x\|\ge b/\sqrt2\})<\varepsilon/2$ for $g\in\{A,B\}$. By the strong law of large numbers, $\mathcal{T}_b$ converges almost surely to a limit smaller than $\varepsilon$, and, under (C2) at $t$, the suprema tend to zero in probability, so that $\Pr\{|\hat m_t(H)-a_H(t)|>2\varepsilon\}\to0$ and $\Pr\{|\hat S_{r\mid s}(t)-F_{r\mid s}(t)|>2\varepsilon\}\to0$. These bounds do not use (C1) or the uniqueness of $\pi^\star$. Combined with Step~2, $\hat S_{r\mid s}(t)\to\mu_{r\mid s}(t)$ in probability, which gives the convergence of $\hat\Lambda(t)$ and $\hat\Gamma(t)$, and, if (C1) holds at $t$ and $\pi^\star$ is unique, $\hat m_t(H)\to m_t(H)$ in probability for every $H$, which gives that of $\hat\Gamma_j(t)$, a fixed linear combination of the $\hat m_t(H)$. This proves (i).\\
\indent \textit{Step 4: uniformity and targets.} Under the uniform version of (C2) in (ii), the bounds in Step~3 hold uniformly over $t\in[0,\tau]$ with the same $b$, because $\mathcal{T}_b$ does not depend on $t$, so that $\sup_t|\hat m_t(H)-a_H(t)|$ and $\sup_t|\hat S_{r\mid s}(t)-F_{r\mid s}(t)|$ tend to zero in probability. The functions $F_{r\mid s}$ and $\mu_{r\mid s}$ are nonincreasing and right-continuous, with left limits $\int S_r(t-\mid x)\,\hat P_s(\mathrm{d}x)$ and $\int S_r(t-\mid x)\,P_s(\mathrm{d}x)$ by dominated convergence, and the strong law of large numbers applies at each $t$ to both the values and the left limits. As in the proof of the Glivenko--Cantelli theorem, for $\varepsilon>0$ there are points $0=u_0<\dots<u_L=\tau$ with $\mu_{r\mid s}(u_{l-1})-\mu_{r\mid s}(u_l-)\le\varepsilon$, and monotonicity gives
\begin{equation*}
\sup_{t\in[0,\tau]}\bigl|F_{r\mid s}(t)-\mu_{r\mid s}(t)\bigr|
\le\max_{0\le l\le L}\bigl|F_{r\mid s}(u_l)-\mu_{r\mid s}(u_l)\bigr|+\max_{1\le l\le L}\bigl|F_{r\mid s}(u_l-)-\mu_{r\mid s}(u_l-)\bigr|+\varepsilon,
\end{equation*}
so that $F_{r\mid s}\to\mu_{r\mid s}$ uniformly on $[0,\tau]$ almost surely. Hence $\sup_t|\hat S_{r\mid s}(t)-\mu_{r\mid s}(t)|\to0$ in probability, which gives the uniform convergence of $\hat\Lambda$ and $\hat\Gamma$, and, since $|\int\hat\Lambda\,\mathrm{d}\nu-\Lambda_\nu|\le\nu([0,\tau])\sup_t|\hat\Lambda(t)-\Lambda(t)|$ by Proposition~1, that of $\int\hat\Lambda\,\mathrm{d}\nu$, and likewise for $\int\hat\Gamma\,\mathrm{d}\nu$. For $\int\hat\Gamma_j\,\mathrm{d}\nu$, suppose that $\pi^\star$ is unique and that (C1) holds at $\nu$-almost every $t$, as it does under the conditions of~(ii). The functions $a_H$ and $t\mapsto m_t(H)$ are right-continuous, the latter by dominated convergence, and hence Borel measurable, and, by Step~2, $a_H(t)\to m_t(H)$ on $\mathcal{E}_0$ for $\nu$-almost every $t$; since $|a_H(t)-m_t(H)|\le1$, dominated convergence gives $\int|a_H(t)-m_t(H)|\,\nu(\mathrm{d}t)\to0$ on $\mathcal{E}_0$. Therefore
\begin{equation*}
\Bigl|\int\hat m_t(H)\,\nu(\mathrm{d}t)-\int m_t(H)\,\nu(\mathrm{d}t)\Bigr|
\le\nu([0,\tau])\sup_{t\in[0,\tau]}\bigl|\hat m_t(H)-a_H(t)\bigr|+\int\bigl|a_H(t)-m_t(H)\bigr|\,\nu(\mathrm{d}t)
\to0
\end{equation*}
in probability, and $\int\hat\Gamma_j\,\mathrm{d}\nu\to\Gamma_{j,\nu}$ because both sides are the same linear combinations of these integrals, by Proposition~1 for $\Gamma_{j,\nu}$. Finally, suppose that $\pi^\star$ is unique, that (C1) holds at every $t$, and that $u\mapsto S_g(u\mid x)$ is continuous for every $x\in\mathcal{X}$. Then $t\mapsto m_t(H)$ is continuous on $[0,\tau]$ by dominated convergence, $a_H$ and $t\mapsto m_t(H)$ are nonincreasing, and, by Step~2, $a_H(t)\to m_t(H)$ on $\mathcal{E}_0$ for every $t$. For $\varepsilon>0$, choose $0=u_0<\dots<u_L=\tau$ with $m_{u_{l-1}}(H)-m_{u_l}(H)\le\varepsilon$; monotonicity gives $\sup_t|a_H(t)-m_t(H)|\le\max_l|a_H(u_l)-m_{u_l}(H)|+\varepsilon$, so that $a_H(t)\to m_t(H)$ uniformly on $[0,\tau]$ on $\mathcal{E}_0$. Hence $\sup_t|\hat m_t(H)-m_t(H)|\to0$ in probability for every $H$, which gives the uniform convergence of $\hat\Gamma_j$.
\end{proof}

\indent If the MSD coupling is not unique, as may happen with discrete covariates, Step~1 shows that, on an event of probability one, every subsequence of $(\hat\pi^\star)$ has a further subsequence that converges weakly to an MSD coupling, and Steps~2 and~3 then show that the distance from $\hat\Gamma_j(t)$ to the set of $\Gamma_j^\pi(t)$ over MSD couplings $\pi$ tends to zero in probability under (C1) and (C2) at $t$. Continuity in (C1) is with respect to the relative topology of $\mathcal{X}$ and imposes no restriction on covariates with finite support. For a correctly specified Cox model, (C2) holds uniformly over $t\in[0,\tau]$ under the conditions of \citet{andersengill1982}, because $\hat\beta_g\to\beta_g$ and the Breslow estimator is uniformly consistent on $[0,\tau]$, with the model formula as the extension. For a fixed grid and fixed quadrature weights, part~(i) gives $\hat\Gamma_{j,\nu}\to\sum_{k=0}^K\omega_{\nu,k}\Gamma_j(t_k)$. For the Monte Carlo approximation, $|\hat\Gamma_j^{(R)}(t)-\Gamma_j^{(R)}(t)|\le2\max_H|\hat m_t(H)-m_t(H)|$, where $\Gamma_j^{(R)}(t)$ is computed with the same permutations and with $m_t$ in place of $\hat m_t$; since $\Gamma_j^{(R)}(t)$ is an average of $R$ independent terms with mean $\Gamma_j(t)$ and absolute value at most one, $\hat\Gamma_j^{(R)}(t)\to\Gamma_j(t)$ in probability under the conditions of part~(i) if $R\to\infty$.

\section*{S6. Simulation Details}

\noindent \textbf{Covariates and the MSD coupling.} The covariates are $X_A\sim N_4(0,\Sigma_X)$ and $X_B\sim N_4(\zeta,\Sigma_X)$ with $\zeta=(0.6,-0.4,0,0.4)^\top$, where $\Sigma_X$ has unit diagonal entries, $(\Sigma_X)_{13}=(\Sigma_X)_{31}=0.7$, and all other entries equal to $0.3$. Then $s_j=1$ for every $j$, and, for any coupling $\pi$, $\mathbb{E}_\pi(X_B-X_A)=\zeta$ gives
\begin{equation*}
\mathbb{E}_\pi\Bigl\{\sum_{j=1}^4(X_{Aj}-X_{Bj})^2\Bigr\}=\|\zeta\|^2+\mathbb{E}_\pi\bigl\{\|X_B-X_A-\zeta\|^2\bigr\},
\end{equation*}
which is minimized if and only if $X_B=X_A+\zeta$ almost surely. Since $X_A+\zeta\sim P_B$, the MSD coupling is unique and is given by this translation. Under it, $X_{A3}=X_{B3}$, so that switching $X_3$ leaves every hybrid covariate vector unchanged and $\Gamma_3(t)=0$; and $\Gamma_4(t)=0$ because $S_A(t\mid x)$ and $S_B(t\mid x)$ do not depend on $x_4$.\\
\noindent \textbf{Event and censoring times.} In Scenario~1, $\Theta_g(t\mid x)=\Theta_{0g}(t)\exp(x^\top\beta_g)$ with $\Theta_{0A}(t)=0.08\,t^{1.5}$ and $\Theta_{0B}(t)=0.10\,t^{1.5}$, $\beta_A=(0.5,-0.4,0.6,0)^\top$, and $\beta_B=(0.8,-0.4,0.6,0)^\top$; since $\beta_A$ is not a scalar multiple of $\beta_B$, $\Sbar_t$ is not additive by Proposition~2 of the main text. In Scenario~2,
\begin{equation*}
\log T_g=\alpha_g-\gamma_gX_{g1}-0.2X_{g1}^2+0.4X_{g2}-0.4X_{g1}X_{g3}+0.7\,Z_g,
\qquad Z_g\sim N(0,1),
\end{equation*}
with $Z_g$ independent of $X_g$, $(\alpha_A,\alpha_B)=(1.6,1.45)$, and $(\gamma_A,\gamma_B)=(0.4,0.6)$. Given $X_g$, $C_g$ is independent of $T_g$ and exponential with rate $\lambda_C\exp\{0.7\,\ind(X_{g1}>0)\}$, with $(\lambda_C,\tau)=(0.08,3)$ in Scenario~1 and $(0.07,4)$ in Scenario~2. Then (A1) holds, and (A2) holds with $\eta_0=\exp(-\lambda_C e^{0.7}\tau)$, which is $0.62$ and $0.57$ in the two scenarios. About 20\% to 25\% of the subjects in each group are censored before $\tau$, and 15\% to 45\% remain at risk at $\tau$.\\
\noindent \textbf{True values.} The coalition values in Eq.~(4) of the main text are computed for all $2^4$ coalitions by Monte Carlo integration over $10^6$ draws of $X_A$, with $X_B=X_A+\zeta$, on a fine grid of $[0,\tau]$, and the aggregate effects are computed from the same draws. The effects on the RMST are obtained by numerical integration of these curves (Proposition~1 of the main text).\\
\noindent \textbf{Estimation.} The empirical MSD coupling is computed by solving the discrete optimal transport problem exactly, and, since $p=4$, the exact allocation is used. GBM uses the negative log partial likelihood with shrinkage $0.05$. Its depth, in $\{1,2,3,4\}$, and number of trees, in $\{20,50,100,200,300,500,1000,2000\}$, are those minimizing the sum over the two groups of the fivefold cross-validated IPCW integrated Brier score over $[0,\tau]$, with $G_g$ estimated by a random survival forest fitted to the censoring times, so that both groups are fitted with the same values. RSF has 300 trees, minimum node size $30$, and $\lfloor\sqrt{p}\rfloor=2$ candidate covariates at each split. The baseline cumulative hazards of Cox and GBM are estimated by the Breslow estimator. Since the fitted survival functions of the three models are step functions with jumps at the observed event times, the quadrature for the RMST is exact (Section~S5).\\
\noindent \textbf{Summaries.} The time averages in Section~3 of the main text are computed by the trapezoidal rule on $t=k\tau/60$, $k\in[60]$, with all effects equal to $0$ at $t=0$, and the expectations by averages over the replications.

\noindent \textbf{Results.} Table~\ref{tab:s-sim-data} summarizes the simulated data, Table~\ref{tab:s-sim-avg} gives the time-averaged absolute bias and RMSE of the effect curves, and Tables~\ref{tab:s-sim-s1} and~\ref{tab:s-sim-s2} give the bias and RMSE of the effects at $t\in\{\tau/3,2\tau/3,\tau\}$ and on the RMST.

\begin{table}[!t]
\centering
\caption{Simulated data: percentages of subjects censored before $\tau$ and at risk at $\tau$, and numbers of events before $\tau$ (means over replications).}
\label{tab:s-sim-data}
\small
\begin{tabular}{@{}rrlrrr@{}}
\toprule
Scenario & $n_A=n_B$ & Group & Censored before $\tau$ (\%) & At risk at $\tau$ (\%) & Events before $\tau$ \\
\midrule
1 & 500 & A & 24.1 & 44.1 & 159.2 \\
1 & 500 & B & 22.0 & 27.6 & 252.0 \\
1 & 2000 & A & 24.1 & 44.1 & 635.3 \\
1 & 2000 & B & 22.1 & 27.6 & 1007.3 \\
2 & 500 & A & 24.1 & 29.5 & 232.2 \\
2 & 500 & B & 19.6 & 14.8 & 328.2 \\
2 & 2000 & A & 24.1 & 29.4 & 929.3 \\
2 & 2000 & B & 19.8 & 14.8 & 1309.6 \\
\bottomrule
\end{tabular}
\end{table}

\begin{table}[!t]
\centering
\caption{Time-averaged absolute bias and root mean squared error (RMSE) of the estimated effect curves over $[0,\tau]$, by scenario, predictive model, and sample size per group (1000 replications). Size: time-averaged absolute value of the true effect.}
\label{tab:s-sim-avg}
\footnotesize
\setlength{\tabcolsep}{3.2pt}
\begin{tabular}{@{}llrrrrrrrrrrrr@{}}
\toprule
 &  & \multicolumn{6}{c}{$n_A=n_B=500$} & \multicolumn{6}{c}{$n_A=n_B=2000$} \\
\cmidrule(lr){3-8}\cmidrule(lr){9-14}
 &  & \multicolumn{2}{c}{Cox} & \multicolumn{2}{c}{GBM} & \multicolumn{2}{c}{RSF} & \multicolumn{2}{c}{Cox} & \multicolumn{2}{c}{GBM} & \multicolumn{2}{c}{RSF} \\
\cmidrule(lr){3-4}\cmidrule(lr){5-6}\cmidrule(lr){7-8}\cmidrule(lr){9-10}\cmidrule(lr){11-12}\cmidrule(lr){13-14}
Effect & Size & $|\mathrm{Bias}|$ & RMSE & $|\mathrm{Bias}|$ & RMSE & $|\mathrm{Bias}|$ & RMSE & $|\mathrm{Bias}|$ & RMSE & $|\mathrm{Bias}|$ & RMSE & $|\mathrm{Bias}|$ & RMSE \\
\midrule
\multicolumn{14}{@{}l}{\textit{Scenario 1}} \\
$\Delta$ & 0.155 & 0.000 & 0.027 & 0.005 & 0.028 & 0.004 & 0.028 & 0.001 & 0.014 & 0.003 & 0.014 & 0.004 & 0.015 \\
$\Lambda$ & 0.067 & 0.000 & 0.025 & 0.015 & 0.032 & 0.018 & 0.033 & 0.000 & 0.013 & 0.007 & 0.016 & 0.008 & 0.017 \\
$\Gamma$ & 0.088 & 0.001 & 0.015 & 0.010 & 0.019 & 0.016 & 0.024 & 0.001 & 0.008 & 0.004 & 0.009 & 0.007 & 0.012 \\
$\Gamma_1$ & 0.062 & 0.000 & 0.010 & 0.004 & 0.012 & 0.007 & 0.013 & 0.000 & 0.005 & 0.002 & 0.006 & 0.002 & 0.007 \\
$\Gamma_2$ & 0.025 & 0.000 & 0.006 & 0.005 & 0.008 & 0.009 & 0.011 & 0.000 & 0.003 & 0.003 & 0.004 & 0.005 & 0.006 \\
$\Gamma_3$ & 0.000 & 0.001 & 0.007 & 0.001 & 0.007 & 0.001 & 0.007 & 0.000 & 0.004 & 0.000 & 0.004 & 0.000 & 0.003 \\
$\Gamma_4$ & 0.000 & 0.000 & 0.003 & 0.000 & 0.003 & 0.000 & 0.003 & 0.000 & 0.001 & 0.000 & 0.001 & 0.000 & 0.002 \\
\midrule
\multicolumn{14}{@{}l}{\textit{Scenario 2}} \\
$\Delta$ & 0.195 & 0.019 & 0.036 & 0.004 & 0.030 & 0.006 & 0.030 & 0.019 & 0.026 & 0.003 & 0.016 & 0.006 & 0.017 \\
$\Lambda$ & 0.055 & 0.028 & 0.042 & 0.017 & 0.032 & 0.029 & 0.040 & 0.028 & 0.035 & 0.012 & 0.018 & 0.013 & 0.019 \\
$\Gamma$ & 0.140 & 0.009 & 0.018 & 0.014 & 0.023 & 0.029 & 0.035 & 0.009 & 0.013 & 0.011 & 0.016 & 0.017 & 0.021 \\
$\Gamma_1$ & 0.094 & 0.012 & 0.019 & 0.006 & 0.016 & 0.016 & 0.022 & 0.012 & 0.015 & 0.006 & 0.011 & 0.010 & 0.015 \\
$\Gamma_2$ & 0.046 & 0.006 & 0.010 & 0.007 & 0.011 & 0.012 & 0.015 & 0.006 & 0.008 & 0.005 & 0.007 & 0.006 & 0.008 \\
$\Gamma_3$ & 0.000 & 0.000 & 0.002 & 0.000 & 0.005 & 0.000 & 0.005 & 0.000 & 0.001 & 0.000 & 0.002 & 0.000 & 0.002 \\
$\Gamma_4$ & 0.000 & 0.000 & 0.004 & 0.000 & 0.003 & 0.000 & 0.003 & 0.000 & 0.002 & 0.000 & 0.002 & 0.000 & 0.002 \\
\bottomrule
\end{tabular}
\end{table}

\begin{table}[!t]
\centering
\caption{Scenario~1: bias and root mean squared error (RMSE) of the estimated effects on the survival probability at $t\in\{\tau/3,2\tau/3,\tau\}$ and on the RMST, by predictive model and sample size per group (1000 replications).}
\label{tab:s-sim-s1}
\footnotesize
\setlength{\tabcolsep}{3.2pt}
\begin{tabular}{@{}lllrrrrrrrrrrrr@{}}
\toprule
 &  &  & \multicolumn{6}{c}{$n_A=n_B=500$} & \multicolumn{6}{c}{$n_A=n_B=2000$} \\
\cmidrule(lr){4-9}\cmidrule(lr){10-15}
 &  &  & \multicolumn{2}{c}{Cox} & \multicolumn{2}{c}{GBM} & \multicolumn{2}{c}{RSF} & \multicolumn{2}{c}{Cox} & \multicolumn{2}{c}{GBM} & \multicolumn{2}{c}{RSF} \\
\cmidrule(lr){4-5}\cmidrule(lr){6-7}\cmidrule(lr){8-9}\cmidrule(lr){10-11}\cmidrule(lr){12-13}\cmidrule(lr){14-15}
Target & Effect & Truth & Bias & RMSE & Bias & RMSE & Bias & RMSE & Bias & RMSE & Bias & RMSE & Bias & RMSE \\
\midrule
$S(\tau/3)$ & $\Delta$ & 0.140 & 0.000 & 0.024 & 0.004 & 0.025 & 0.007 & 0.026 & 0.000 & 0.013 & 0.003 & 0.013 & 0.007 & 0.015 \\
 & $\Lambda$ & 0.066 & 0.000 & 0.023 & 0.012 & 0.028 & 0.019 & 0.032 & 0.000 & 0.012 & 0.006 & 0.014 & 0.011 & 0.017 \\
 & $\Gamma$ & 0.073 & 0.000 & 0.012 & $-$0.008 & 0.015 & $-$0.013 & 0.019 & 0.000 & 0.006 & $-$0.003 & 0.008 & $-$0.004 & 0.009 \\
 & $\Gamma_1$ & 0.052 & 0.000 & 0.008 & $-$0.003 & 0.009 & $-$0.004 & 0.011 & 0.000 & 0.004 & $-$0.001 & 0.005 & 0.000 & 0.006 \\
 & $\Gamma_2$ & 0.021 & 0.000 & 0.004 & $-$0.004 & 0.007 & $-$0.007 & 0.008 & 0.000 & 0.002 & $-$0.002 & 0.003 & $-$0.004 & 0.004 \\
 & $\Gamma_3$ & 0.000 & 0.000 & 0.006 & 0.000 & 0.005 & $-$0.001 & 0.006 & 0.000 & 0.003 & 0.000 & 0.003 & 0.000 & 0.003 \\
 & $\Gamma_4$ & 0.000 & 0.000 & 0.002 & 0.000 & 0.002 & 0.000 & 0.003 & 0.000 & 0.001 & 0.000 & 0.001 & 0.000 & 0.002 \\
\addlinespace
$S(2\tau/3)$ & $\Delta$ & 0.207 & 0.000 & 0.031 & 0.007 & 0.033 & 0.002 & 0.033 & 0.001 & 0.016 & 0.005 & 0.017 & 0.001 & 0.016 \\
 & $\Lambda$ & 0.088 & 0.000 & 0.030 & 0.020 & 0.038 & 0.023 & 0.040 & 0.000 & 0.015 & 0.010 & 0.019 & 0.011 & 0.019 \\
 & $\Gamma$ & 0.119 & $-$0.001 & 0.018 & $-$0.013 & 0.024 & $-$0.021 & 0.028 & 0.001 & 0.009 & $-$0.005 & 0.011 & $-$0.009 & 0.014 \\
 & $\Gamma_1$ & 0.084 & 0.000 & 0.012 & $-$0.006 & 0.014 & $-$0.009 & 0.016 & 0.000 & 0.006 & $-$0.002 & 0.007 & $-$0.003 & 0.008 \\
 & $\Gamma_2$ & 0.034 & 0.000 & 0.007 & $-$0.007 & 0.010 & $-$0.011 & 0.013 & 0.000 & 0.003 & $-$0.004 & 0.005 & $-$0.006 & 0.007 \\
 & $\Gamma_3$ & 0.000 & $-$0.001 & 0.008 & $-$0.001 & 0.008 & $-$0.001 & 0.008 & 0.000 & 0.004 & 0.000 & 0.004 & 0.000 & 0.004 \\
 & $\Gamma_4$ & 0.000 & 0.000 & 0.004 & 0.000 & 0.003 & 0.000 & 0.004 & 0.000 & 0.002 & 0.000 & 0.002 & 0.000 & 0.002 \\
\addlinespace
$S(\tau)$ & $\Delta$ & 0.217 & 0.000 & 0.033 & 0.006 & 0.035 & $-$0.010 & 0.035 & 0.001 & 0.017 & 0.005 & 0.018 & $-$0.011 & 0.020 \\
 & $\Lambda$ & 0.083 & 0.000 & 0.031 & 0.022 & 0.040 & 0.019 & 0.037 & 0.000 & 0.016 & 0.011 & 0.021 & 0.005 & 0.018 \\
 & $\Gamma$ & 0.134 & $-$0.001 & 0.020 & $-$0.016 & 0.027 & $-$0.028 & 0.034 & 0.001 & 0.010 & $-$0.007 & 0.013 & $-$0.016 & 0.019 \\
 & $\Gamma_1$ & 0.095 & 0.000 & 0.014 & $-$0.007 & 0.016 & $-$0.014 & 0.020 & 0.000 & 0.007 & $-$0.003 & 0.008 & $-$0.008 & 0.011 \\
 & $\Gamma_2$ & 0.039 & 0.000 & 0.008 & $-$0.008 & 0.012 & $-$0.014 & 0.015 & 0.000 & 0.004 & $-$0.004 & 0.006 & $-$0.008 & 0.009 \\
 & $\Gamma_3$ & 0.000 & $-$0.001 & 0.009 & $-$0.001 & 0.009 & $-$0.001 & 0.009 & 0.000 & 0.005 & 0.000 & 0.005 & 0.000 & 0.005 \\
 & $\Gamma_4$ & 0.000 & 0.000 & 0.004 & 0.000 & 0.004 & 0.000 & 0.004 & 0.000 & 0.002 & 0.000 & 0.002 & 0.000 & 0.002 \\
\addlinespace
RMST & $\Delta$ & 0.465 & $-$0.001 & 0.061 & 0.014 & 0.065 & 0.005 & 0.065 & 0.002 & 0.031 & 0.010 & 0.033 & 0.004 & 0.032 \\
 & $\Lambda$ & 0.202 & 0.001 & 0.057 & 0.044 & 0.077 & 0.053 & 0.081 & 0.001 & 0.028 & 0.022 & 0.039 & 0.025 & 0.040 \\
 & $\Gamma$ & 0.263 & $-$0.002 & 0.040 & $-$0.030 & 0.052 & $-$0.048 & 0.062 & 0.002 & 0.020 & $-$0.012 & 0.025 & $-$0.021 & 0.031 \\
 & $\Gamma_1$ & 0.187 & $-$0.001 & 0.027 & $-$0.013 & 0.031 & $-$0.020 & 0.034 & 0.001 & 0.014 & $-$0.005 & 0.015 & $-$0.007 & 0.017 \\
 & $\Gamma_2$ & 0.076 & 0.001 & 0.015 & $-$0.015 & 0.023 & $-$0.026 & 0.029 & 0.000 & 0.007 & $-$0.008 & 0.012 & $-$0.014 & 0.016 \\
 & $\Gamma_3$ & 0.000 & $-$0.002 & 0.019 & $-$0.002 & 0.018 & $-$0.002 & 0.018 & 0.001 & 0.010 & 0.001 & 0.009 & 0.000 & 0.009 \\
 & $\Gamma_4$ & 0.000 & 0.000 & 0.008 & 0.001 & 0.007 & 0.000 & 0.008 & 0.000 & 0.004 & 0.000 & 0.004 & $-$0.001 & 0.005 \\
\bottomrule
\end{tabular}
\end{table}

\begin{table}[!t]
\centering
\caption{Scenario~2: bias and root mean squared error (RMSE) of the estimated effects on the survival probability at $t\in\{\tau/3,2\tau/3,\tau\}$ and on the RMST, by predictive model and sample size per group (1000 replications).}
\label{tab:s-sim-s2}
\footnotesize
\setlength{\tabcolsep}{2.9pt}
\begin{tabular}{@{}lllrrrrrrrrrrrr@{}}
\toprule
 &  &  & \multicolumn{6}{c}{$n_A=n_B=500$} & \multicolumn{6}{c}{$n_A=n_B=2000$} \\
\cmidrule(lr){4-9}\cmidrule(lr){10-15}
 &  &  & \multicolumn{2}{c}{Cox} & \multicolumn{2}{c}{GBM} & \multicolumn{2}{c}{RSF} & \multicolumn{2}{c}{Cox} & \multicolumn{2}{c}{GBM} & \multicolumn{2}{c}{RSF} \\
\cmidrule(lr){4-5}\cmidrule(lr){6-7}\cmidrule(lr){8-9}\cmidrule(lr){10-11}\cmidrule(lr){12-13}\cmidrule(lr){14-15}
Target & Effect & Truth & Bias & RMSE & Bias & RMSE & Bias & RMSE & Bias & RMSE & Bias & RMSE & Bias & RMSE \\
\midrule
$S(\tau/3)$ & $\Delta$ & 0.208 & 0.035 & 0.046 & 0.006 & 0.032 & 0.006 & 0.031 & 0.034 & 0.037 & 0.003 & 0.016 & 0.001 & 0.015 \\
 & $\Lambda$ & 0.060 & 0.046 & 0.055 & 0.018 & 0.032 & 0.032 & 0.042 & 0.047 & 0.049 & 0.016 & 0.020 & 0.013 & 0.018 \\
 & $\Gamma$ & 0.148 & $-$0.012 & 0.019 & $-$0.012 & 0.023 & $-$0.026 & 0.031 & $-$0.013 & 0.015 & $-$0.012 & 0.016 & $-$0.012 & 0.016 \\
 & $\Gamma_1$ & 0.104 & $-$0.008 & 0.015 & $-$0.002 & 0.016 & $-$0.012 & 0.020 & $-$0.009 & 0.011 & $-$0.006 & 0.011 & $-$0.006 & 0.011 \\
 & $\Gamma_2$ & 0.043 & $-$0.004 & 0.009 & $-$0.009 & 0.012 & $-$0.012 & 0.014 & $-$0.004 & 0.006 & $-$0.006 & 0.007 & $-$0.005 & 0.007 \\
 & $\Gamma_3$ & 0.000 & 0.000 & 0.002 & 0.000 & 0.005 & $-$0.001 & 0.005 & 0.000 & 0.001 & 0.000 & 0.003 & 0.000 & 0.003 \\
 & $\Gamma_4$ & 0.000 & 0.000 & 0.003 & 0.000 & 0.003 & $-$0.001 & 0.003 & 0.000 & 0.002 & 0.000 & 0.002 & 0.000 & 0.002 \\
\addlinespace
$S(2\tau/3)$ & $\Delta$ & 0.236 & 0.004 & 0.031 & 0.001 & 0.033 & $-$0.003 & 0.033 & 0.004 & 0.017 & $-$0.001 & 0.017 & $-$0.007 & 0.018 \\
 & $\Lambda$ & 0.065 & 0.001 & 0.031 & 0.019 & 0.036 & 0.034 & 0.046 & 0.002 & 0.016 & 0.013 & 0.020 & 0.016 & 0.022 \\
 & $\Gamma$ & 0.170 & 0.003 & 0.018 & $-$0.018 & 0.027 & $-$0.037 & 0.041 & 0.002 & 0.009 & $-$0.015 & 0.018 & $-$0.022 & 0.024 \\
 & $\Gamma_1$ & 0.110 & 0.012 & 0.019 & $-$0.008 & 0.018 & $-$0.022 & 0.026 & 0.011 & 0.013 & $-$0.008 & 0.012 & $-$0.015 & 0.017 \\
 & $\Gamma_2$ & 0.061 & $-$0.009 & 0.013 & $-$0.009 & 0.014 & $-$0.014 & 0.017 & $-$0.009 & 0.010 & $-$0.006 & 0.008 & $-$0.007 & 0.009 \\
 & $\Gamma_3$ & 0.000 & 0.000 & 0.003 & 0.000 & 0.005 & 0.000 & 0.005 & 0.000 & 0.001 & 0.000 & 0.002 & 0.000 & 0.002 \\
 & $\Gamma_4$ & 0.000 & 0.000 & 0.005 & $-$0.001 & 0.004 & 0.000 & 0.004 & 0.000 & 0.002 & 0.000 & 0.002 & 0.000 & 0.002 \\
\addlinespace
$S(\tau)$ & $\Delta$ & 0.209 & $-$0.020 & 0.037 & $-$0.002 & 0.032 & $-$0.014 & 0.034 & $-$0.021 & 0.026 & $-$0.004 & 0.017 & $-$0.018 & 0.024 \\
 & $\Lambda$ & 0.056 & $-$0.036 & 0.047 & 0.015 & 0.034 & 0.027 & 0.040 & $-$0.035 & 0.039 & 0.008 & 0.018 & 0.012 & 0.019 \\
 & $\Gamma$ & 0.153 & 0.016 & 0.023 & $-$0.018 & 0.026 & $-$0.041 & 0.044 & 0.014 & 0.017 & $-$0.012 & 0.015 & $-$0.030 & 0.031 \\
 & $\Gamma_1$ & 0.094 & 0.023 & 0.028 & $-$0.010 & 0.017 & $-$0.026 & 0.029 & 0.023 & 0.024 & $-$0.008 & 0.011 & $-$0.020 & 0.021 \\
 & $\Gamma_2$ & 0.059 & $-$0.008 & 0.012 & $-$0.006 & 0.012 & $-$0.015 & 0.017 & $-$0.008 & 0.009 & $-$0.004 & 0.006 & $-$0.010 & 0.011 \\
 & $\Gamma_3$ & 0.000 & 0.000 & 0.002 & 0.000 & 0.004 & 0.000 & 0.004 & 0.000 & 0.001 & 0.000 & 0.002 & 0.000 & 0.002 \\
 & $\Gamma_4$ & 0.000 & 0.000 & 0.005 & $-$0.001 & 0.004 & 0.000 & 0.004 & 0.000 & 0.002 & 0.000 & 0.002 & 0.000 & 0.002 \\
\addlinespace
RMST & $\Delta$ & 0.781 & 0.050 & 0.101 & 0.014 & 0.093 & $-$0.001 & 0.089 & 0.048 & 0.067 & 0.003 & 0.048 & $-$0.016 & 0.049 \\
 & $\Lambda$ & 0.220 & 0.060 & 0.104 & 0.068 & 0.103 & 0.115 & 0.137 & 0.064 & 0.077 & 0.048 & 0.061 & 0.050 & 0.062 \\
 & $\Gamma$ & 0.561 & $-$0.010 & 0.057 & $-$0.054 & 0.086 & $-$0.116 & 0.130 & $-$0.015 & 0.033 & $-$0.045 & 0.057 & $-$0.067 & 0.074 \\
 & $\Gamma_1$ & 0.377 & 0.010 & 0.050 & $-$0.022 & 0.058 & $-$0.065 & 0.080 & 0.007 & 0.026 & $-$0.024 & 0.038 & $-$0.040 & 0.049 \\
 & $\Gamma_2$ & 0.184 & $-$0.020 & 0.037 & $-$0.029 & 0.042 & $-$0.048 & 0.055 & $-$0.022 & 0.027 & $-$0.019 & 0.025 & $-$0.025 & 0.029 \\
 & $\Gamma_3$ & 0.000 & 0.000 & 0.008 & $-$0.001 & 0.017 & $-$0.002 & 0.017 & 0.000 & 0.004 & 0.000 & 0.009 & $-$0.001 & 0.009 \\
 & $\Gamma_4$ & 0.000 & 0.000 & 0.014 & $-$0.002 & 0.012 & $-$0.002 & 0.011 & 0.000 & 0.007 & $-$0.001 & 0.006 & $-$0.001 & 0.006 \\
\bottomrule
\end{tabular}
\end{table}

\FloatBarrier

\section*{S7. Application Details}

\begin{figure}[!t]
\centering
\includegraphics[width=0.8\textwidth]{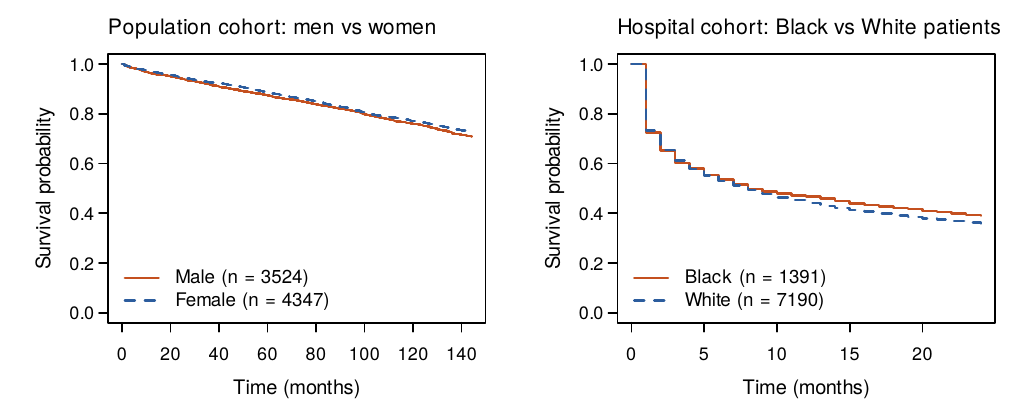}
\caption{Kaplan--Meier curves by group up to $\tau$.}
\label{fig:s-app-km}
\end{figure}

\begin{figure}[!t]
\centering
\includegraphics[width=\textwidth]{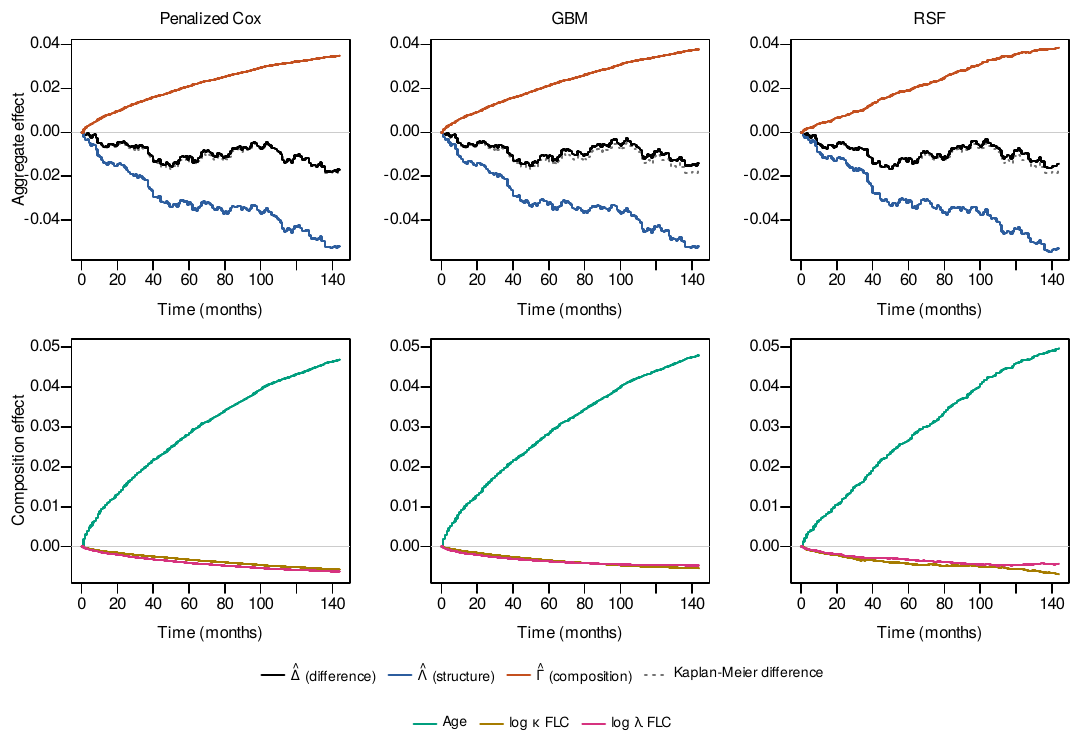}
\caption{Population cohort (men vs.\ women): effect curves by predictive model, averaged over five fits with different random seeds. Top: aggregate effects and the Kaplan--Meier difference (dotted). Bottom: covariate-specific composition effects.}
\label{fig:s-app-flchain}
\end{figure}

\begin{figure}[!t]
\centering
\includegraphics[width=\textwidth]{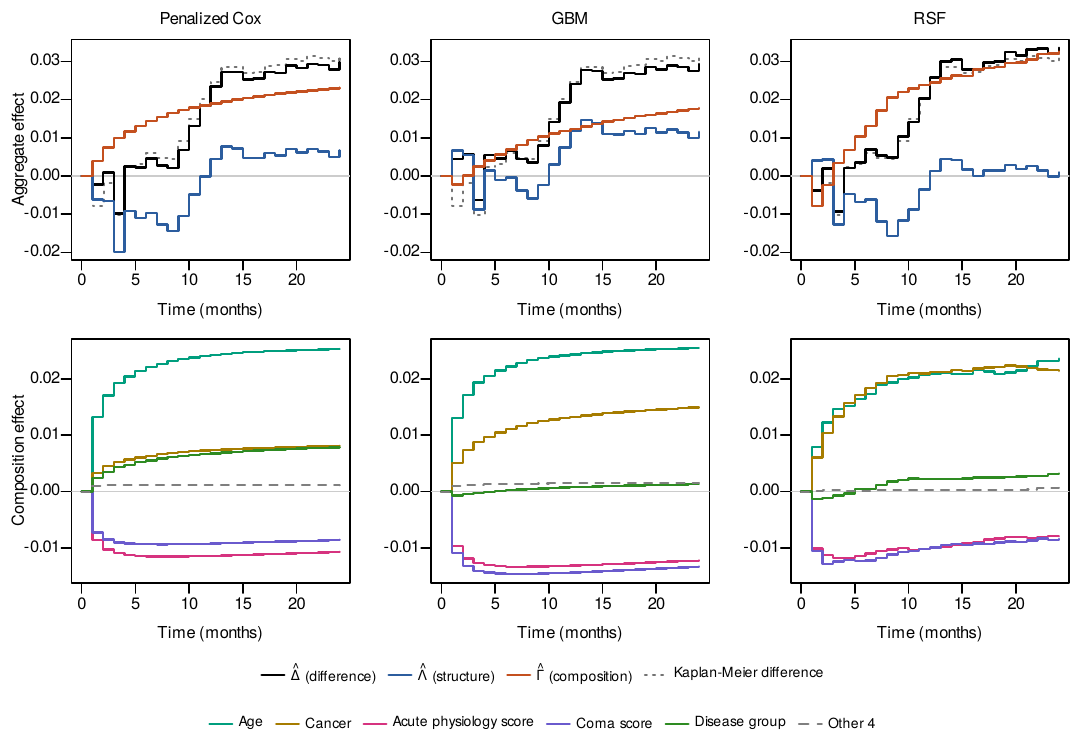}
\caption{Hospital cohort (Black vs.\ White patients): effect curves by predictive model, averaged over five fits with different random seeds. Top: aggregate effects and the Kaplan--Meier difference (dotted). Bottom: covariate-specific composition effects of the five covariates with the largest effects on the RMST, and the sum over the others (dashed).}
\label{fig:s-app-support}
\end{figure}

\begin{figure}[!t]
\centering
\includegraphics[width=0.6\textwidth]{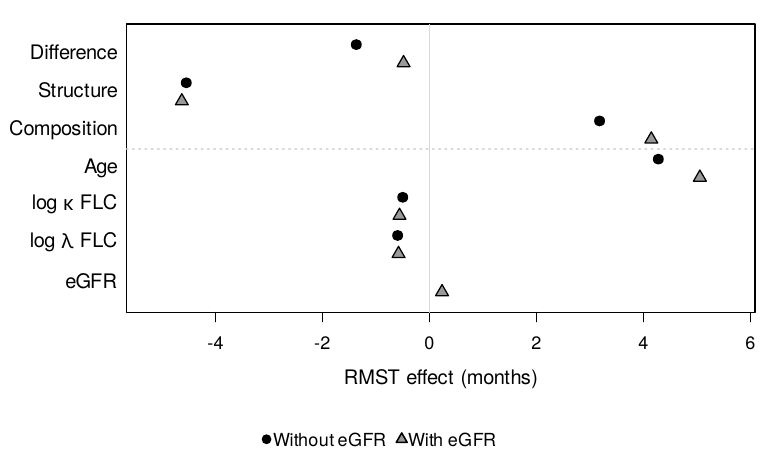}
\caption{Population cohort: effects on the RMST up to $\tau$ from the penalized Cox model without and with the eGFR as an additional covariate (the latter for the subjects with serum creatinine), averaged over five fits with different random seeds.}
\label{fig:s-app-sens}
\end{figure}

\noindent \textbf{Data.} The population cohort is the data set flchain distributed with the R package survival, a random half of the cohort of \citet{dispenzierietal2012}. Of the 7874 subjects, three with zero follow-up are removed. The survival time is the time in months (days divided by 30.4375 and rounded up) from the serum sample to death or censoring. The covariates are age (years) and the logarithms of the $\kappa$ and $\lambda$ FLC concentrations (mg/dL), whose distributions are right-skewed. For the sensitivity analysis, the estimated glomerular filtration rate (eGFR) is computed from serum creatinine, age, and sex by the CKD-EPI 2021 equation \citep{inkeretal2021} for the 6521 subjects with serum creatinine. The hospital cohort is the data set support2 of the Study to Understand Prognoses and Preferences for Outcomes and Risks of Treatments \citep{knausetal1995}, distributed by the Department of Biostatistics, Vanderbilt University. Of the 9105 patients, 8582 are Black or White, and one with a missing covariate is removed. The survival time is the time in months (rounded up, and at least one) from study entry to death or censoring. The covariates are age, sex, disease group (eight categories), cancer (none, yes, metastatic), number of comorbidities, diabetes, dementia, and the APACHE III acute physiology score and the coma score on study day 3. The indicators of disease group and of cancer enter the MSD criterion as coordinates, and those of each covariate are switched together, so that each categorical covariate is one player. Table~\ref{tab:s-app-data} summarizes the analysis data, Tables~\ref{tab:s-app-cov-flchain} and~\ref{tab:s-app-cov-support} compare the covariates, and Figure~\ref{fig:s-app-km} shows the Kaplan--Meier curves.\\
\noindent \textbf{Predictive models.} The penalized Cox model \citep{simonetal2011} and GBM with the negative log partial likelihood \citep{ridgeway1999} use the Breslow estimator, and RSF \citep{ishwaranetal2008} uses log-rank splitting (Section~S4). The models are fitted separately in each group, and their hyperparameters are selected from the grids in Table~\ref{tab:s-app-settings} by the cross-validated integrated Brier score over $[0,\tau]$, with censoring weights from the Kaplan--Meier estimator. The models are compared by nested cross-validation, with fivefold outer cross-validation repeated five times and threefold cross-validation for the tuning within each outer training part (Tables~\ref{tab:s-app-cv-flchain} and~\ref{tab:s-app-cv-support}). The final models are tuned by fivefold cross-validation on all subjects of each group and fitted with five random seeds, which change the folds and the randomness of GBM and RSF. The reported effects are averages over these fits; since the decomposition is linear in the fitted survival functions for a given coupling, they are the decomposition of the averaged fitted survival functions.\\
\noindent \textbf{Coupling and allocation.} The empirical MSD coupling is computed exactly, and, with $p=3$ (population cohort) and $p=9$ (hospital cohort) players, the exact allocation is used. The fitted survival functions are step functions with jumps at integer months, so that the quadrature for the RMST on the monthly grid is exact (Section~S5).\\
\noindent \textbf{Results.} Tables~\ref{tab:s-app-rmst-flchain} and~\ref{tab:s-app-rmst-support} give the effects on the RMST for all covariates and models, Figures~\ref{fig:s-app-flchain} and~\ref{fig:s-app-support} the effect curves for each model, and Figure~\ref{fig:s-app-sens} the effects in the population cohort with the eGFR as an additional covariate.

\begin{table}[!t]
\centering
\footnotesize
\caption{Analysis data. Events: events up to $\tau$ ($A/B$); $\tau$ in months; $\hat G(\tau)$: Kaplan--Meier estimate of the censoring survival function at $\tau$, the smaller of the two groups; $\Delta_{\mathrm{KM}}$: Kaplan--Meier difference in the RMST up to $\tau$; $p$: number of covariates (players); AUC: cross-validated area under the ROC curve of a ridge logistic regression of the group on the covariates; Support: number of pairs with positive mass in the empirical MSD coupling.}
\label{tab:s-app-data}
\begin{tabular}{lrrrrrrrr}
\toprule
Analysis ($A$ vs.\ $B$) & $n_A/n_B$ & Events & $\tau$ & $\hat G(\tau)$ & $\Delta_{\mathrm{KM}}$ & $p$ & AUC & Support \\
\midrule
Population cohort: men vs.\ women & 3524/4347 & 947/1105 & 144 & 0.63 & $-$1.48 & 3 & 0.59 & 7870 \\
Population cohort: men vs.\ women, with eGFR & 2932/3589 & 843/1018 & 144 & 0.65 & $-$0.76 & 4 & 0.62 & 6533 \\
Hospital cohort: Black vs.\ White patients & 1391/7190 & 835/4543 & 24 & 0.69 & 0.39 & 9 & 0.66 & 8580 \\
\bottomrule
\end{tabular}
\end{table}

\begin{table}[!t]
\centering
\footnotesize
\caption{Population cohort: group means of the covariates and standardized mean differences (SMD, $A-B$, pooled standard deviation).}
\label{tab:s-app-cov-flchain}
\begin{tabular}{lrrr}
\toprule
Covariate & Male & Female & SMD \\
\midrule
Age (years) & 63.13 & 65.21 & $-$0.20 \\
log $\kappa$ FLC (mg/dL) & 0.28 & 0.18 & 0.18 \\
log $\lambda$ FLC (mg/dL) & 0.46 & 0.40 & 0.13 \\
\bottomrule
\end{tabular}
\end{table}

\begin{table}[!t]
\centering
\scriptsize
\caption{Hospital cohort: group means of the covariates (proportions for indicators) and standardized mean differences (SMD, $A-B$, pooled standard deviation).}
\label{tab:s-app-cov-support}
\begin{tabular}{lrrr}
\toprule
Covariate & Black & White & SMD \\
\midrule
Age & 57.95 & 64.16 & $-$0.40 \\
Comorbidities & 1.89 & 1.87 & 0.01 \\
Diabetes & 0.25 & 0.19 & 0.15 \\
Dementia & 0.03 & 0.03 & $-$0.01 \\
Acute physiology score & 39.07 & 37.09 & 0.10 \\
Coma score & 15.15 & 11.32 & 0.15 \\
Cancer: Yes & 0.10 & 0.15 & $-$0.14 \\
Cancer: Metastatic & 0.17 & 0.21 & $-$0.10 \\
Disease group: CHF & 0.19 & 0.14 & 0.13 \\
Disease group: COPD & 0.07 & 0.12 & $-$0.14 \\
Disease group: Cirrhosis & 0.04 & 0.06 & $-$0.06 \\
Disease group: Coma & 0.09 & 0.06 & 0.10 \\
Disease group: Colon cancer & 0.03 & 0.06 & $-$0.13 \\
Disease group: Lung cancer & 0.08 & 0.11 & $-$0.09 \\
Disease group: MOSF with malignancy & 0.08 & 0.08 & 0.02 \\
Sex (male) & 0.50 & 0.58 & $-$0.14 \\
\bottomrule
\end{tabular}
\end{table}

\begin{table}[!t]
\centering
\footnotesize
\caption{Hyperparameter grids and cross-validation. For GBM, the number of trees is selected along each fit, with 0 trees giving a constant risk score; for RSF, values of mtry above the number of covariate columns are equivalent to that number.}
\label{tab:s-app-settings}
\begin{tabular}{p{3.4cm}p{9cm}}
\toprule
Setting & Population cohort and Hospital cohort \\
\midrule
Nested cross-validation & 5-fold, 5 repetitions \\
Tuning (within outer training parts) & 3-fold, 1 repetition \\
Tuning (final models) & 5-fold, 1 repetition \\
Seeds (final models) & 5 \\
Penalized Cox & $\alpha\in\{0, 0.5, 1\}$; 30 values of $\lambda$ (smallest/largest $=0.001$) \\
GBM & depth \{1, 2, 3, 4, 5\}; shrinkage \{0.05\}; min.\ node size \{10, 30, 100\}; trees \{0, 50, 100, 200, 300, 500, 1000, 2000\}; subsampling 0.5 \\
RSF & 300 trees; mtry \{1, 2, 3, 4, 6, 8\}; node size \{20, 50, 100, 200, 400\}; split rule \{log-rank\} \\
Allocation & exact \\
\bottomrule
\end{tabular}
\end{table}

\begin{table}[!t]
\centering
\footnotesize
\caption{Population cohort: nested cross-validation. IBS: integrated Brier score over $[0,\tau]$, mean (standard deviation) over the five repetitions; $R^2$: relative reduction of the IBS compared with the Kaplan--Meier estimator (KM); C: Harrell's C-index of the predicted RMST.}
\label{tab:s-app-cv-flchain}
\begin{tabular}{lrrrrrr}
\toprule
& \multicolumn{3}{c}{$A$ (Male)} & \multicolumn{3}{c}{$B$ (Female)} \\
\cmidrule(lr){2-4}\cmidrule(lr){5-7}
Model & IBS$\times100$ & $R^2$ & C & IBS$\times100$ & $R^2$ & C \\
\midrule
\multicolumn{7}{l}{\textit{Population cohort: men vs.\ women}} \\
KM & 12.04 (0.00) & -- & 0.50 & 11.34 (0.00) & -- & 0.50 \\
Penalized Cox & 8.97 (0.01) & 0.255 & 0.79 & 8.17 (0.00) & 0.280 & 0.81 \\
GBM & 9.04 (0.03) & 0.249 & 0.78 & 8.12 (0.03) & 0.284 & 0.81 \\
RSF & 9.09 (0.03) & 0.245 & 0.78 & 8.23 (0.01) & 0.275 & 0.80 \\
\addlinespace
\multicolumn{7}{l}{\textit{Population cohort: men vs.\ women, with eGFR}} \\
KM & 12.77 (0.00) & -- & 0.50 & 12.41 (0.00) & -- & 0.50 \\
Penalized Cox & 9.44 (0.02) & 0.261 & 0.79 & 8.98 (0.01) & 0.276 & 0.80 \\
GBM & 9.39 (0.03) & 0.265 & 0.79 & 8.89 (0.02) & 0.284 & 0.80 \\
RSF & 9.49 (0.02) & 0.257 & 0.78 & 8.97 (0.02) & 0.277 & 0.80 \\
\bottomrule
\end{tabular}
\end{table}

\begin{table}[!t]
\centering
\footnotesize
\caption{Hospital cohort: nested cross-validation. IBS: integrated Brier score over $[0,\tau]$, mean (standard deviation) over the five repetitions; $R^2$: relative reduction of the IBS compared with the Kaplan--Meier estimator (KM); C: Harrell's C-index of the predicted RMST.}
\label{tab:s-app-cv-support}
\begin{tabular}{lrrrrrr}
\toprule
& \multicolumn{3}{c}{$A$ (Black)} & \multicolumn{3}{c}{$B$ (White)} \\
\cmidrule(lr){2-4}\cmidrule(lr){5-7}
Model & IBS$\times100$ & $R^2$ & C & IBS$\times100$ & $R^2$ & C \\
\midrule
\multicolumn{7}{l}{\textit{Hospital cohort: Black vs.\ White patients}} \\
KM & 23.18 (0.00) & -- & 0.50 & 22.89 (0.00) & -- & 0.50 \\
Penalized Cox & 17.47 (0.05) & 0.246 & 0.75 & 18.30 (0.01) & 0.201 & 0.72 \\
GBM & 17.54 (0.11) & 0.243 & 0.75 & 18.21 (0.04) & 0.204 & 0.72 \\
RSF & 17.40 (0.10) & 0.250 & 0.74 & 18.18 (0.03) & 0.206 & 0.72 \\
\bottomrule
\end{tabular}
\end{table}

\begin{table}[!t]
\centering
\footnotesize
\caption{Population cohort (men vs.\ women): effects on the RMST up to $\tau=144$ months (Kaplan--Meier difference $-1.481$). Estimates averaged over five fits with different random seeds, and their range.}
\label{tab:s-app-rmst-flchain}
\begin{tabular}{lrrrrrr}
\toprule
& \multicolumn{2}{c}{Penalized Cox} & \multicolumn{2}{c}{GBM} & \multicolumn{2}{c}{RSF} \\
\cmidrule(lr){2-3}\cmidrule(lr){4-5}\cmidrule(lr){6-7}
Effect & Estimate & Range & Estimate & Range & Estimate & Range \\
\midrule
$\hat\Delta$ & $-$1.369 & [$-$1.418, $-$1.329] & $-$1.225 & [$-$1.376, $-$0.957] & $-$1.331 & [$-$1.492, $-$1.096] \\
$\hat\Lambda$ & $-$4.548 & [$-$4.568, $-$4.532] & $-$4.526 & [$-$4.674, $-$4.201] & $-$4.485 & [$-$4.792, $-$4.086] \\
$\hat\Gamma$ & 3.179 & [3.149, 3.203] & 3.302 & [3.244, 3.357] & 3.154 & [2.990, 3.304] \\
\midrule
Age & 4.277 & [4.252, 4.298] & 4.320 & [4.221, 4.379] & 4.240 & [4.134, 4.329] \\
log $\kappa$ FLC & $-$0.502 & [$-$0.511, $-$0.494] & $-$0.506 & [$-$0.531, $-$0.459] & $-$0.602 & [$-$0.681, $-$0.532] \\
log $\lambda$ FLC & $-$0.597 & [$-$0.601, $-$0.591] & $-$0.512 & [$-$0.528, $-$0.485] & $-$0.484 & [$-$0.584, $-$0.431] \\
\bottomrule
\end{tabular}
\end{table}

\begin{table}[!t]
\centering
\footnotesize
\caption{Hospital cohort (Black vs.\ White patients): effects on the RMST up to $\tau=24$ months (Kaplan--Meier difference $0.391$). Estimates averaged over five fits with different random seeds, and their range.}
\label{tab:s-app-rmst-support}
\begin{tabular}{lrrrrrr}
\toprule
& \multicolumn{2}{c}{Penalized Cox} & \multicolumn{2}{c}{GBM} & \multicolumn{2}{c}{RSF} \\
\cmidrule(lr){2-3}\cmidrule(lr){4-5}\cmidrule(lr){6-7}
Effect & Estimate & Range & Estimate & Range & Estimate & Range \\
\midrule
$\hat\Delta$ & 0.368 & [0.362, 0.375] & 0.395 & [0.310, 0.515] & 0.420 & [0.373, 0.449] \\
$\hat\Lambda$ & $-$0.033 & [$-$0.037, $-$0.028] & 0.145 & [0.042, 0.283] & $-$0.050 & [$-$0.074, $-$0.020] \\
$\hat\Gamma$ & 0.400 & [0.396, 0.403] & 0.250 & [0.224, 0.282] & 0.471 & [0.447, 0.490] \\
\midrule
Age & 0.529 & [0.526, 0.531] & 0.532 & [0.523, 0.542] & 0.441 & [0.426, 0.447] \\
Cancer & 0.159 & [0.158, 0.161] & 0.285 & [0.277, 0.300] & 0.444 & [0.435, 0.455] \\
Acute physiology score & $-$0.254 & [$-$0.255, $-$0.253] & $-$0.292 & [$-$0.298, $-$0.285] & $-$0.223 & [$-$0.228, $-$0.213] \\
Coma score & $-$0.206 & [$-$0.206, $-$0.206] & $-$0.321 & [$-$0.331, $-$0.311] & $-$0.236 & [$-$0.237, $-$0.232] \\
Disease group & 0.146 & [0.144, 0.147] & 0.014 & [0.001, 0.028] & 0.038 & [0.033, 0.040] \\
Sex (male) & 0.021 & [0.020, 0.022] & 0.013 & [0.010, 0.017] & 0.012 & [0.011, 0.013] \\
Diabetes & 0.020 & [0.019, 0.021] & 0.017 & [0.014, 0.022] & $-$0.003 & [$-$0.008, $-$0.001] \\
Comorbidities & $-$0.015 & [$-$0.015, $-$0.014] & 0.002 & [$-$0.003, 0.007] & $-$0.003 & [$-$0.004, $-$0.001] \\
Dementia & 0.001 & [0.001, 0.001] & 0.000 & [0.000, 0.000] & 0.001 & [0.001, 0.001] \\
\bottomrule
\end{tabular}
\end{table}

\FloatBarrier

\label{lastpage}


\begin{thebibliography}{}

\bibitem[Aalen(1978)]{aalen1978}
Aalen, O. (1978).
Nonparametric inference for a family of counting processes.
\textit{The Annals of Statistics}, 6(4), 701--726.

\bibitem[Andersen et al.(1993)]{andersenetal1993}
Andersen, P. K., Borgan, {\O}., Gill, R. D., \& Keiding, N. (1993).
\textit{Statistical Models Based on Counting Processes}.
New York: Springer.

\bibitem[Andersen and Gill(1982)]{andersengill1982}
Andersen, P. K., \& Gill, R. D. (1982).
Cox's regression model for counting processes: A large sample study.
\textit{The Annals of Statistics}, 10(4), 1100--1120.

\bibitem[Andersen et al.(2004)]{andersenetal2004}
Andersen, P. K., Hansen, M. G., \& Klein, J. P. (2004).
Regression analysis of restricted mean survival time based on pseudo-observations.
\textit{Lifetime Data Analysis}, 10(4), 335--350.

\bibitem[Andersen et al.(2003)]{andersenetal2003}
Andersen, P. K., Klein, J. P., \& Rosth{\o}j, S. (2003).
Generalised linear models for correlated pseudo-observations, with applications to multi-state models.
\textit{Biometrika}, 90(1), 15--27.

\bibitem[Blinder(1973)]{blinder1973}
Blinder, A. S. (1973).
Wage discrimination: Reduced form and structural estimates.
\textit{Journal of Human Resources}, 8(4), 436--455.

\bibitem[Brenier(1991)]{brenier1991}
Brenier, Y. (1991).
Polar factorization and monotone rearrangement of vector-valued functions.
\textit{Communications on Pure and Applied Mathematics}, 44(4), 375--417.

\bibitem[Breslow(1972)]{breslow1972}
Breslow, N. E. (1972).
Discussion of the paper by D. R. Cox.
\textit{Journal of the Royal Statistical Society: Series B}, 34(2), 216--217.

\bibitem[Castro et al.(2009)]{castroetal2009}
Castro, J., G\'omez, D., \& Tejada, J. (2009).
Polynomial calculation of the Shapley value based on sampling.
\textit{Computers \& Operations Research}, 36(5), 1726--1730.

\bibitem[Chernozhukov et al.(2013)]{chernozhukovetal2013}
Chernozhukov, V., Fern\'andez-Val, I., \& Melly, B. (2013).
Inference on counterfactual distributions.
\textit{Econometrica}, 81(6), 2205--2268.

\bibitem[Cox(1972)]{cox1972}
Cox, D. R. (1972).
Regression models and life-tables.
\textit{Journal of the Royal Statistical Society: Series B}, 34(2), 187--220.

\bibitem[Delgado and Garc\'ia-Suaza(2025)]{delgadogarciasuaza2025}
Delgado, M. A., \& Garc\'ia-Suaza, A. (2025).
Counterfactual duration analysis.
\textit{Econometrics}, 13(4), 42.

\bibitem[DiNardo et al.(1996)]{dinardoetal1996}
DiNardo, J., Fortin, N. M., \& Lemieux, T. (1996).
Labor market institutions and the distribution of wages, 1973--1992: A semiparametric approach.
\textit{Econometrica}, 64(5), 1001--1044.

\bibitem[Dispenzieri et al.(2012)]{dispenzierietal2012}
Dispenzieri, A., Katzmann, J. A., Kyle, R. A., Larson, D. R., Therneau, T. M., Colby, C. L., Clark, R. J., Mead, G. P., Kumar, S., Melton, L. J., III, \& Rajkumar, S. V. (2012).
Use of nonclonal serum immunoglobulin free light chains to predict overall survival in the general population.
\textit{Mayo Clinic Proceedings}, 87(6), 517--523.

\bibitem[Eberly et al.(2013)]{eberlyetal2013}
Eberly, L. E., Hodges, J. S., Savik, K., Gurvich, O., Bliss, D. Z., \& Mueller, C. (2013).
Extending the Peters--Belson approach for assessing disparities to right censored time-to-event outcomes.
\textit{Statistics in Medicine}, 32(23), 4006--4020.

\bibitem[Fairlie(2005)]{fairlie2005}
Fairlie, R. W. (2005).
An extension of the Blinder--Oaxaca decomposition technique to logit and probit models.
\textit{Journal of Economic and Social Measurement}, 30(4), 305--316.

\bibitem[Fortin et al.(2011)]{fortinetal2011}
Fortin, N., Lemieux, T., \& Firpo, S. (2011).
Decomposition methods in economics.
In O. Ashenfelter \& D. Card (Eds.), \textit{Handbook of Labor Economics} (Vol. 4A, pp. 1--102).
Amsterdam: Elsevier.

\bibitem[Friedman(2001)]{friedman2001}
Friedman, J. H. (2001).
Greedy function approximation: A gradient boosting machine.
\textit{The Annals of Statistics}, 29(5), 1189--1232.

\bibitem[Graf et al.(1999)]{grafetal1999}
Graf, E., Schmoor, C., Sauerbrei, W., \& Schumacher, M. (1999).
Assessment and comparison of prognostic classification schemes for survival data.
\textit{Statistics in Medicine}, 18(17--18), 2529--2545.

\bibitem[Hern\'an(2010)]{hernan2010}
Hern\'an, M. A. (2010).
The hazards of hazard ratios.
\textit{Epidemiology}, 21(1), 13--15.

\bibitem[Inker et al.(2021)]{inkeretal2021}
Inker, L. A., Eneanya, N. D., Coresh, J., Tighiouart, H., Wang, D., Sang, Y., et al. (2021).
New creatinine- and cystatin C-based equations to estimate GFR without race.
\textit{The New England Journal of Medicine}, 385(19), 1737--1749.

\bibitem[Ishwaran et al.(2008)]{ishwaranetal2008}
Ishwaran, H., Kogalur, U. B., Blackstone, E. H., \& Lauer, M. S. (2008).
Random survival forests.
\textit{The Annals of Applied Statistics}, 2(3), 841--860.

\bibitem[Jackson and VanderWeele(2018)]{jacksonvanderweele2018}
Jackson, J. W., \& VanderWeele, T. J. (2018).
Decomposition analysis to identify intervention targets for reducing disparities.
\textit{Epidemiology}, 29(6), 825--835.

\bibitem[Kaplan and Meier(1958)]{kaplanmeier1958}
Kaplan, E. L., \& Meier, P. (1958).
Nonparametric estimation from incomplete observations.
\textit{Journal of the American Statistical Association}, 53(282), 457--481.

\bibitem[Katzman et al.(2018)]{katzmanetal2018}
Katzman, J. L., Shaham, U., Cloninger, A., Bates, J., Jiang, T., \& Kluger, Y. (2018).
DeepSurv: Personalized treatment recommender system using a Cox proportional hazards deep neural network.
\textit{BMC Medical Research Methodology}, 18, 24.

\bibitem[Knaus et al.(1995)]{knausetal1995}
Knaus, W. A., Harrell, F. E., Jr., Lynn, J., Goldman, L., Phillips, R. S., Connors, A. F., Jr., Dawson, N. V., Fulkerson, W. J., Jr., Califf, R. M., Desbiens, N., Layde, P., Oye, R. K., Bellamy, P. E., Hakim, R. B., \& Wagner, D. P. (1995).
The SUPPORT prognostic model: Objective estimates of survival for seriously ill hospitalized adults.
\textit{Annals of Internal Medicine}, 122(3), 191--203.

\bibitem[Koh(2026)]{koh2026}
Koh, H. (2026).
Model-agnostic decomposition of the difference in mean response between two groups via game-theoretic attribution with minimum-switching-distortion coupling.
\textit{arXiv preprint} arXiv:2611.38556.
\url{https://doi.org/10.48550/arXiv.2611.38556}.

\bibitem[Krzyzi\'nski et al.(2023)]{krzyzinskietal2023}
Krzyzi\'nski, M., Spytek, M., Baniecki, H., \& Biecek, P. (2023).
SurvSHAP(t): Time-dependent explanations of machine learning survival models.
\textit{Knowledge-Based Systems}, 262, 110234.

\bibitem[Lundberg and Lee(2017)]{lundberglee2017}
Lundberg, S. M., \& Lee, S.-I. (2017).
A unified approach to interpreting model predictions.
In \textit{Advances in Neural Information Processing Systems} (Vol. 30, pp. 4765--4774).

\bibitem[Martinussen and Vansteelandt(2013)]{martinussenvansteelandt2013}
Martinussen, T., \& Vansteelandt, S. (2013).
On collapsibility and confounding bias in Cox and Aalen regression models.
\textit{Lifetime Data Analysis}, 19(3), 279--296.

\bibitem[Nelson(1972)]{nelson1972}
Nelson, W. (1972).
Theory and applications of hazard plotting for censored failure data.
\textit{Technometrics}, 14(4), 945--966.

\bibitem[Oaxaca(1973)]{oaxaca1973}
Oaxaca, R. L. (1973).
Male-female wage differentials in urban labor markets.
\textit{International Economic Review}, 14(3), 693--709.

\bibitem[Owen(1977)]{owen1977}
Owen, G. (1977).
Values of games with a priori unions.
In R. Henn \& O. Moeschlin (Eds.),
\textit{Mathematical Economics and Game Theory: Essays in Honor of Oskar Morgenstern}
(Lecture Notes in Economics and Mathematical Systems, Vol. 141, pp. 76--88).
Berlin: Springer.

\bibitem[Phillips et al.(1996)]{phillipsetal1996}
Phillips, R. S., Hamel, M. B., Teno, J. M., Bellamy, P., Broste, S. K., Califf, R. M., Vidaillet, H., Davis, R. B., Muhlbaier, L. H., Connors, A. F., Jr., Lynn, J., \& Goldman, L. (1996).
Race, resource use, and survival in seriously ill hospitalized adults.
\textit{Journal of General Internal Medicine}, 11(7), 387--396.

\bibitem[Powers and Yun(2009)]{powersyun2009}
Powers, D. A., \& Yun, M.-S. (2009).
Multivariate decomposition for hazard rate models.
\textit{Sociological Methodology}, 39(1), 233--263.

\bibitem[Ridgeway(1999)]{ridgeway1999}
Ridgeway, G. (1999).
The state of boosting.
\textit{Computing Science and Statistics}, 31, 172--181.

\bibitem[Royston and Parmar(2013)]{roystonparmar2013}
Royston, P., \& Parmar, M. K. B. (2013).
Restricted mean survival time: An alternative to the hazard ratio for the design and analysis of randomized trials with a time-to-event outcome.
\textit{BMC Medical Research Methodology}, 13, 152.

\bibitem[Shapley(1953)]{shapley1953}
Shapley, L. S. (1953).
A value for $n$-person games.
In H. W. Kuhn \& A. W. Tucker (Eds.), \textit{Contributions to the Theory of Games II} (Annals of Mathematics Studies, Vol. 28, pp. 307--317).
Princeton, NJ: Princeton University Press.

\bibitem[Shorrocks(2013)]{shorrocks2013}
Shorrocks, A. F. (2013).
Decomposition procedures for distributional analysis: A unified framework based on the Shapley value.
\textit{Journal of Economic Inequality}, 11(1), 99--126.

\bibitem[Simon et al.(2011)]{simonetal2011}
Simon, N., Friedman, J., Hastie, T., \& Tibshirani, R. (2011).
Regularization paths for Cox's proportional hazards model via coordinate descent.
\textit{Journal of Statistical Software}, 39(5), 1--13.

\bibitem[Tian et al.(2014)]{tianetal2014}
Tian, L., Zhao, L., \& Wei, L. J. (2014).
Predicting the restricted mean event time with the subject's baseline covariates in survival analysis.
\textit{Biostatistics}, 15(2), 222--233.

\bibitem[Varadarajan(1958)]{varadarajan1958}
Varadarajan, V. S. (1958).
On the convergence of sample probability distributions.
\textit{Sankhy\=a}, 19(1--2), 23--26.

\bibitem[Villani(2009)]{villani2009}
Villani, C. (2009).
\textit{Optimal Transport: Old and New}.
Berlin: Springer.

\bibitem[Westling et al.(2024)]{westlingetal2024}
Westling, T., Luedtke, A., Gilbert, P. B., \& Carone, M. (2024).
Inference for treatment-specific survival curves using machine learning.
\textit{Journal of the American Statistical Association}, 119(546), 1541--1553.

\bibitem[Williams et al.(1995)]{williamsetal1995}
Williams, J. F., Zimmerman, J. E., Wagner, D. P., Hawkins, M., \& Knaus, W. A. (1995).
African-American and white patients admitted to the intensive care unit: Is there a difference in therapy and outcome?
\textit{Critical Care Medicine}, 23(4), 626--636.

\end{thebibliography}
\end{document}